\documentclass[pdflatex,sn-basic]{sn-jnl}

\usepackage{graphicx}%
\usepackage{multirow}%
\usepackage{amsmath,amssymb,amsfonts}%
\usepackage{xcolor}%
\usepackage{textcomp}%
\usepackage{manyfoot}%
\usepackage{booktabs}%
\usepackage[title]{appendix}%
\usepackage{float}
\newcommand{\arcsec}{^{\prime\prime}}

\begin{document}

\title[Dark Sands, Clear Skies]{Dark Sands, Clear Skies: A Satellite-Based Search for Optical Observatory Sites across the Arabian Gulf States}

\author*[1]{\fnm{Wathela} \sur{Alhassan}}\email{wathelahamed@gmail.com}

\author[2]{\fnm{T.} \sur{Bulik}}

\author[1]{\fnm{N.} \sur{Guessoum}}

\affil*[1]{\orgdiv{Department of Physics, College of Arts and Sciences},
\orgname{American University of Sharjah}, \orgaddress{\street{PO Box 26666},
\city{Sharjah}, \country{United Arab Emirates}}}

\affil[2]{\orgdiv{Astronomical Observatory}, \orgname{University of Warsaw},
\orgaddress{\street{Aleje Ujazdowskie 4}, \postcode{00-478}, \city{Warsaw},
\country{Poland}}}

\abstract{The Arab states of the Gulf occupy a gap in longitude between the major optical
observatories of Europe, Africa and Asia, yet no site survey has resolved their terrain or
the sky glow of their rapidly growing cities. We present a uniform search for optical
observatory sites across the six states of the Gulf Cooperation Council on a 15$''$
($\approx$460\,m) grid, based solely on open satellite and reanalysis data. Nine criteria,
including the clear-night fraction, artificial sky brightness, aerosol optical depth (AOD),
precipitable water vapour (PWV), wind speed at 250\,hPa and elevation, are combined by
multi-criteria analysis on fixed scales, so that sites are comparable between countries and
with observatories elsewhere. Sky glow is propagated from all sources within 300\,km and
calibrated against the World Atlas of artificial night-sky brightness. The sensitivity of the
ranking to the criterion weights is quantified with 200 Monte Carlo realisations of randomly
perturbed weights. Against more than 4600 days of AERONET sun-photometer measurements, the
daily AOD and PWV reach correlation coefficients of $r=0.82$ and 0.96, and the method
reproduces the expected ranking of sixteen established observatories. The best sites lie in
the north-western highlands of Saudi Arabia, at elevations near 2000\,m, with about 335
clear nights per year, a near-natural sky background, $\mathrm{AOD}\approx0.17$ and
$\mathrm{PWV}\approx8$\,mm; their suitability falls between that of Paranal and La Silla.
From October to March, the Dhofar mountains of Oman offer the weakest upper-level winds in
the region. The United Arab Emirates, Kuwait and Qatar host sites suited to robotic
telescopes, and Bahrain's best site outscores the region's existing urban observatories. The
ranking is robust to the weights and to the projected growth of light pollution, and provides
a short list for on-site seeing campaigns.}
\maketitle

\section{Introduction}\label{sec:intro}

Optical astronomy in the Gulf region has a thin infrastructure but growing ambitions. More
than a decade ago \citet{Guessoum2013} called for a new generation of observatories to bring
Arab astronomy back to the forefront of the field. Since then the Emirates Mars Mission has
reached Mars \citep{Amiri2022}, the Qatar Exoplanet Survey has discovered transiting planets
with cameras sited abroad \citep{Alsubai2013}, and Saudi Arabia has begun developing AlUla
Manara for a 4\,m-class telescope \citep{Lombardi2025}. In the United Arab Emirates, the
observatory of the Sharjah Academy for Astronomy, Space Sciences and Technology (SAASST)
supports research, student training and public outreach \citep{Fernini2021}. The robotic Al
Khatim Observatory in the Abu Dhabi desert, operating since 2021 and registered with the
Minor Planet Center as M44, follows up asteroids and transients \citep{Odeh2025,Odeh2024}. Several smaller observatories, most of them near the cities of Abu Dhabi, Dubai, Sharjah,
Muscat and Jeddah, report astrometry to the Minor Planet Center.
Further facilities are under construction in Sharjah and planned in Abu Dhabi
\citep{Sharjah24_2025,TheNational2024}.

The case for more telescopes here rests largely on geography. The GCC states lie between
about $16^\circ$ and $32^\circ$\,N, so that 92--98\,per cent of the celestial sphere rises
above their horizon in the course of a year, including the Galactic centre, which culminates
at an altitude of $30^\circ$--$45^\circ$. In longitude, the Gulf states
($35^\circ$--$60^\circ$\,E) fill the gap between the observatories of the Canary Islands
and southern Africa and those of India and China, a gap that robotic networks have yet to
close \citep{Brown2013,Kumar2022}. Continuous longitude coverage is what time-domain and
multi-messenger astronomy need \citep{Abbott2017}, and the Rubin Observatory alert stream
will sharpen that need \citep{Ivezic2019}. Low-Earth-orbit broadband now delivers more than
100\,Mbit\,s$^{-1}$ almost anywhere \citep{Michel2022}, so a robotic telescope no longer has
to be placed where a fibre link exists, although the same constellations contaminate
wide-field images \citep{Tyson2020,HainautWilliams2020}. The question of where the best sky
in the region lies can therefore be asked without regard to existing infrastructure.

Definitive site characterisation requires multi-year ground campaigns
\citep{SarazinRoddier1990,Schoeck2009,Vernin2011,Deng2021}, and because these are costly the
pre-selection of candidates relies on satellite and reanalysis data. Homogeneous satellite
statistics allow clear-night fractions to be compared between sites \citep{Cavazzani2011},
reanalyses provide cloud cover, water vapour and upper-level wind
\citep{Hellemeier2019,OsbornSarazin2018,Lombardi2025}, and such layers have been combined
into suitability maps by multi-criteria analysis \citep{Malczewski1999} for Turkey
\citep{Aksaker2015} and for the globe at 1\,km \citep{Aksaker2020}. For the Arabian
Peninsula, early climatological studies examined the highest summits
\citep{SultanGraham2006}, and \citet{GuessoumAlsaeed2014} screened the MENA region for sites
above 1500\,m that met a set of atmospheric, environmental and physical criteria. The only
systematic satellite-based search is that of \citet{Abdelaziz2017}. It used a $1^\circ$ grid
in which the four smallest Gulf states occupy a handful of cells.

Three limitations recur in this literature. The grids cannot resolve individual summits or
the distance to nearby lights. The input layers are rarely tested against ground data in the
region studied, although satellite aerosol products in particular can be unreliable
\citep{Varela2008}. And a single set of weights is applied, despite the known sensitivity of
composite indices to that choice \citep{Saisana2005}. In addition, light pollution is usually
represented by the radiance of each pixel. Yet the zenith brightness at a site is the sum of
light scattered from sources up to hundreds of kilometres away
\citep{Walker1977,Garstang1989,Cinzano2001,Falchi2016}, and it is growing faster than
satellite radiances suggest \citep{Kyba2017,Kyba2023}.

In this paper we present a uniform search for optical observatory sites across the six
states of the Gulf Cooperation Council (GCC) on a $15\arcsec$ ($\approx460$\,m) grid, using
only open satellite and reanalysis data. Sky glow is propagated over 300\,km, including
sources beyond national borders; the input layers are tested against sun photometers and
independent cloud records; the procedure is applied to established observatories to place
the Gulf candidates on a common scale; and the dependence of the ranking on the weights is
quantified at every location. The analysis is a pre-selection for on-site campaigns and
contains no measurement of seeing.
\section{Data}
\label{sec:data}

\begin{figure}[t]
\centering
\includegraphics[width=\textwidth]{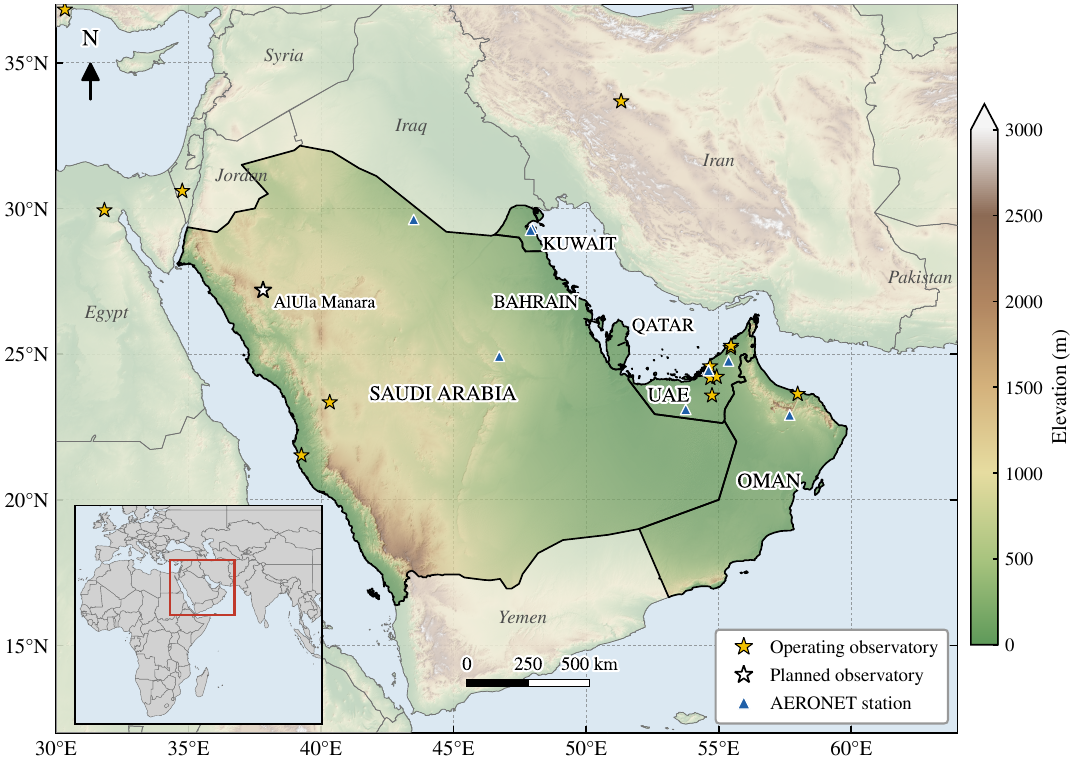}
\caption{Study area. Shaded relief from the Copernicus GLO-30 elevation model over the
reference domain (30--64$^\circ$E, 12--37$^\circ$N), within which artificial sky glow is
modelled; the six GCC states are shown in full colour and neighbouring countries are
subdued. Filled stars mark operating observatories (positions from the Minor Planet Center
list of observatory codes, and for the Iranian National Observatory from its site
description), the open star the planned AlUla Manara observatory \citep{Lombardi2025}, and
triangles the AERONET stations used for validation. The inset shows the location of the
domain. Boundaries from geoBoundaries \citep{Runfola2020}.}
\label{fig:study_area}
\end{figure}

The study area comprises Saudi Arabia, the United Arab Emirates, Oman, Qatar, Kuwait and Bahrain (Fig.~\ref{fig:study_area}), with boundaries from geoBoundaries \citep{Runfola2020}. Each country is analysed
on its own grid; quantities that depend on neighbouring territory are computed on a
reference domain ($30^\circ$--$64^\circ$\,E, $12^\circ$--$37^\circ$\,N) extending at least
300\,km beyond the GCC. The climatological period is 2021--2025. The data sets
(Table~\ref{tab:data}) were reduced to climatological layers in Google Earth Engine
\citep{Gorelick2017}; reanalysis fields are averaged over night-time hours only (18, 21
and 00\,UTC). The MERRA-2 aerosol record available at the time of analysis ends in early September 2025.

\begin{table}[t]
\centering
\caption{Data sets used. Resolutions are native; all layers are brought to the
$15\arcsec$ analysis grid.}
\label{tab:data}
\footnotesize
\begin{tabular}{@{}p{3.3cm}p{4.3cm}p{1.9cm}p{2.6cm}@{}}
\toprule
Quantity & Data set & Resolution & Reference \\
\midrule
Night-time radiance, cloud-free coverage & VIIRS day/night band annual composites, version 2.2 & $15\arcsec$ & \citet{Elvidge2021} \\
Daily night cloud mask & VIIRS Black Marble VNP46A2 & $15\arcsec$ & \citet{Roman2018} \\
Aerosol optical depth, column water vapour & MODIS MAIAC (MCD19A2) & 1\,km & \citet{Lyapustin2018} \\
Aerosol optical depth (reanalysis) & MERRA-2 aerosol analysis & $0.5^\circ\times0.625^\circ$ & \citet{Gelaro2017,Randles2017} \\
Cloud cover, column water vapour & ERA5 hourly & $0.25^\circ$ & \citet{Hersbach2020} \\
Wind speed at 250\,hPa & MERRA-2 single-level diagnostics & $0.5^\circ\times0.625^\circ$ & \citet{Gelaro2017} \\
Night cloud mask (cross-check) & AVHRR PATMOS-x climate data record & $0.1^\circ$ & \citet{Heidinger2014} \\
Elevation & Copernicus DEM GLO-30 & 30\,m & \citet{CopernicusDEM} \\
Land cover & Dynamic World & 10\,m & \citet{Brown2022} \\
Protected areas & World Database on Protected Areas & vector & \citet{WDPA} \\
Site imagery & Sentinel-2 surface reflectance & 10\,m & \citet{Drusch2012} \\
Aerosol and water vapour (ground truth) & AERONET version 3 sun photometers & point & \citet{Holben1998,Giles2019} \\
Sky brightness (calibration) & World atlas of artificial night-sky brightness & $30\arcsec$ & \citet{Falchi2016} \\
\botrule
\end{tabular}
\end{table}

\section{Methods}
\label{sec:methods}

\subsection{Criteria}
\label{sec:layers}

Nine criteria are derived on the $15\arcsec$ grid. The clear-night fraction is the ratio of
cloud-free to total night-time observations in the three most recent VIIRS annual
composites \citep{Elvidge2021}; it refers to the overpass near 01:30 local time. Aerosol
optical depth at 550\,nm is available from MAIAC and from MERRA-2; both are evaluated
against AERONET and the better-performing product is adopted
(Section~\ref{sec:validation}). Extinction is estimated as $k=1.086\,\tau$ mag per airmass.
Precipitable water vapour is the mean MAIAC column water vapour. The mean night-time wind speed at 250\,hPa from MERRA-2 \citep{Gelaro2017} serves as a proxy for free-atmosphere turbulence \citep{SarazinTokovinin2002,Hellemeier2019}. Relative humidity at 2\,m \citep[computed from ERA5-Land temperature and dew point;][]{AlduchovEskridge1996} and
10\,m wind speed describe near-surface conditions. Elevation is the maximum of the 30\,m
terrain in each cell, and prominence is that maximum minus the mean elevation within 10\,km.

Artificial sky glow is modelled by propagating the mean VIIRS radiance $L_j$ of every
source cell $j$ to every cell $i$ of the reference domain,
\begin{equation}
S_i = \sum_{j:\,d_{ij}\le R} L_j\,A_j\,\left(d_{ij}^2 + d_c^2\right)^{-p/2},
\label{eq:skyglow}
\end{equation}
with $A_j$ the source area, $d_{ij}$ the separation, $R=300$\,km, a softening length
$d_c=1$\,km and $p=2.5$ \citep{Walker1977}. The criterion is $\log_{10}S$. It is converted
to zenith brightness by regression against the atlas of \citet{Falchi2016} over GCC land,
adding a natural background of 22.0\,mag\,arcsec$^{-2}$. Evaluating
Equation~(\ref{eq:skyglow}) on the earliest and latest composites of the last decade gives
a growth rate, from which the suitability ten years ahead is projected; because VIIRS is
insensitive to the blue emission of white LEDs this growth is a lower limit
\citep{Kyba2017,Kyba2023}.

\subsection{Suitability and robustness}
\label{sec:mcda}

Each criterion value $x$ is mapped to a score
\begin{equation}
s(x) = \min\!\left[1,\ \max\!\left(0,\ \frac{x - x_\mathrm{worst}}{x_\mathrm{best}-x_\mathrm{worst}}\right)\right]
\label{eq:value}
\end{equation}
between fixed anchors (Table~\ref{tab:criteria}). Unlike the per-region normalisation of
\citet{Abdelaziz2017}, fixed anchors make scores comparable between countries and with
sites elsewhere. Weights $w_k$ come from an analytic hierarchy process \citep{Saaty1977}
with a consistency ratio of 0.015, and the suitability is $U=\sum_k w_k s_k$.

\begin{table}[t]
\centering
\caption{Criteria, value-function anchors and weights. The sky-glow anchors are percentiles
of $\log_{10}S$ over all GCC land.}
\label{tab:criteria}
\small
\begin{tabular}{@{}lllll@{}}
\toprule
Criterion & Unit & Worst anchor & Best anchor & Weight \\
\midrule
Clear-night fraction & -- & 0.55 & 0.95 & 0.235 \\
Artificial sky glow, $\log_{10}S$ & relative & 98th percentile & 2nd percentile & 0.235 \\
Aerosol optical depth, 550\,nm & -- & 0.60 & 0.15 & 0.152 \\
Precipitable water vapour & mm & 30 & 8 & 0.094 \\
Wind speed at 250\,hPa & m\,s$^{-1}$ & 40 & 15 & 0.094 \\
Elevation & m & 0 & 2500 & 0.094 \\
Relative humidity at 2\,m & \% & 80 & 25 & 0.041 \\
Wind speed at 10\,m & m\,s$^{-1}$ & 9 & 2 & 0.028 \\
Prominence within 10\,km & m & 0 & 400 & 0.028 \\
\botrule
\end{tabular}
\end{table}

A cell is feasible if its mean slope is at most $15^\circ$; its Dynamic World
probabilities \citep{Brown2022} of built-up land, water and crops do not exceed 0.20, 0.30
and 0.40; it lies at least 5\,km from any built-up cell or cell brighter than
0.5\,nW\,cm$^{-2}$\,sr$^{-1}$; and it lies at least 2\,km inside the border. Protected
areas \citep{WDPA} are flagged but not excluded.

To quantify the dependence on the weights \citep{Saisana2005}, 200 weight vectors are
drawn from a Dirichlet distribution centred on the adopted weights (concentration 150) and
$U$ is recomputed for each. The robustness $\rho$ of a cell is the fraction of draws in
which it falls in the top 5\,per cent of feasible land in its country.

\subsection{Candidate sites}
\label{sec:sites}

In each country up to ten candidates are selected in order of decreasing $U$ among
feasible cells with $\rho\ge0.8$, with a minimum separation of 25\,km. Each is moved to
the highest point of the 30\,m terrain within 3\,km, where the horizon profile out to
25\,km is computed and a Sentinel-2 composite \citep{Drusch2012} is inspected. Monthly
means of the daily VIIRS cloud mask \citep{Roman2018} and of the other atmospheric
criteria describe the seasonal cycle.

\subsection{Validation}
\label{sec:validation}

No field measurements were made; the layers are instead tested against independent data.
Aerosol optical depth and water vapour are compared with all AERONET stations in the six
countries \citep{Holben1998,Giles2019}, both as station means and day by day, the latter
separating retrieval error from sampling. The clear-night fraction is compared with the
night-time AVHRR PATMOS-x record \citep{Heidinger2014} and with ERA5 cloud cover
\citep{Hersbach2020}. Finally, the complete procedure is applied to sixteen existing
observatories, from Paranal and Mauna Kea to regional sites in Iran, India, Turkey, Egypt
and Morocco, to test whether known sites are ranked sensibly; published ground-based
clear-night fractions are used as a consistency check on rank only, since they pre-date
the study period.

\section{Results}\label{sec:results}

\subsection{Criterion layers}\label{sec:res_layers}

\begin{figure}[t]
\centering
\includegraphics[width=\textwidth]{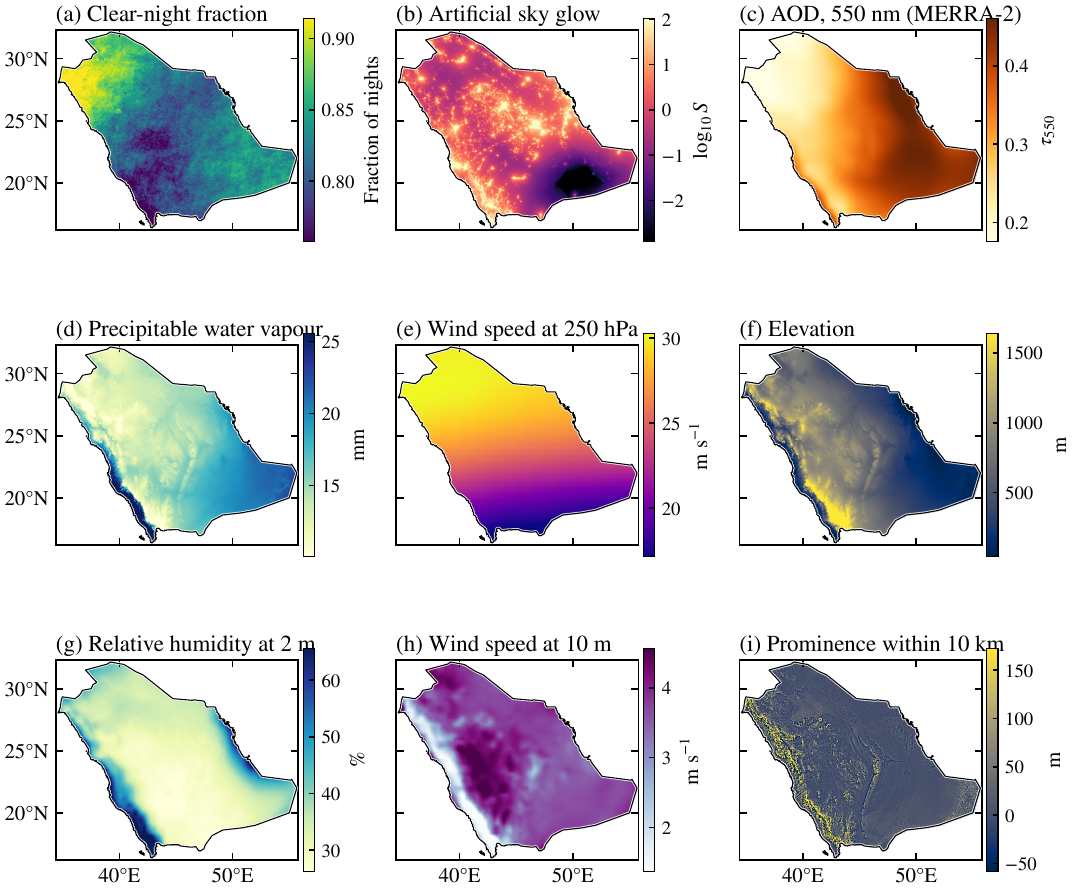}
\caption{The nine criteria over Saudi Arabia: (a) clear-night fraction, (b) sky glow
$\log_{10}S$, (c) aerosol optical depth at 550\,nm (MERRA-2), (d) precipitable water vapour,
(e) wind speed at 250\,hPa, (f) elevation, (g) relative humidity at 2\,m, (h) wind speed at
10\,m and (i) prominence within 10\,km. Colour scales span the 2nd--98th percentiles.}
\label{fig:criteria_saudi}
\end{figure}

Figure~\ref{fig:criteria_saudi} maps the nine criteria for Saudi Arabia; the maps for the
other states are given in Online Resource~1. The clear-night fraction varies little across
the region: national medians lie between 0.82 and 0.85, about 300 cloud-free nights per year
at the time of the VIIRS overpass, and exceed 0.91 only over the north-western Saudi
highlands. Artificial sky glow is the most discriminating criterion. National medians of
$\log_{10}S$ rise from 0.04 in Saudi Arabia and 0.11 in Oman to 1.00 in the United Arab
Emirates, 1.60 in Kuwait, 1.73 in Qatar and 2.71 in Bahrain, and even the darkest decile of
Kuwait, Qatar and Bahrain remains above 0.9. Median aerosol optical depths range from 0.34 in
Saudi Arabia to 0.46 in Kuwait. Precipitable water vapour is lowest over the Saudi interior
(below 9\,mm on the highest summits) and highest along the coasts (20--22\,mm). The
250\,hPa wind speed follows the latitude of the subtropical jet, decreasing from
29--30\,m\,s$^{-1}$ over Kuwait and northern Saudi Arabia to 15\,m\,s$^{-1}$ over Dhofar.
Only Saudi Arabia and Oman contain high terrain, with summits close to 3000\,m in both.

\subsection{Suitability by country}\label{sec:res_countries}

\begin{figure}[t]
\centering
\includegraphics[width=\textwidth]{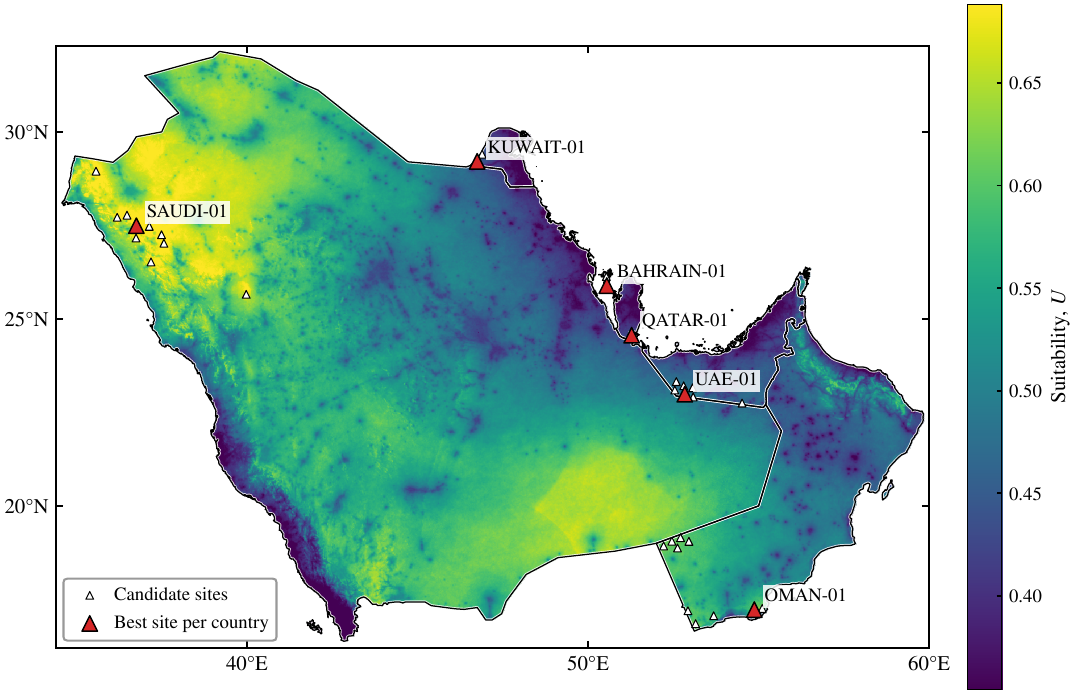}
\caption{Suitability across the GCC on the common scale. Triangles mark the 32 candidate
sites; the best site in each country is labelled. Maps for each country are given in
Online Resource~1.}
\label{fig:gcc_suit}
\end{figure}

Figure~\ref{fig:gcc_suit} shows the suitability across the GCC on the common scale, and
Table~\ref{tab:allsites} (Appendix~\ref{app:sites}) lists all 32 candidates. Steep terrain
and the stand-off from lit or built-up land leave 63 and 59\,per cent of Saudi Arabia and
Oman feasible, but only 34, 10 and 5\,per cent of the United Arab Emirates, Kuwait and
Qatar.

In \emph{Saudi Arabia} the highest values form a continuous belt over the north-western
highlands between the Gulf of Aqaba and AlUla. Nine of the ten candidates lie there
($26.5^\circ$--$29.0^\circ$\,N, $35.6^\circ$--$37.6^\circ$\,E) on summits of 1450--2000\,m;
the tenth is a 2092\,m summit north-east of Medina. They combine clear-night fractions of
0.89--0.92 (323--337 clear nights per year), aerosol optical depths of 0.17--0.22,
precipitable water vapour of 7.6--8.9\,mm and a sky within 0.06\,mag of the natural
background. Their weakness is the wind aloft, 28.6--30.4\,m\,s$^{-1}$ at 250\,hPa. The planned AlUla Manara observatory \citep{Lombardi2025}, selected independently of this
study, lies within this belt, about 30\,km from the candidates SAUDI-05 and SAUDI-09.

The ten candidates in \emph{Oman} form two groups. Five lie in the Dhofar mountains
($16.8^\circ$--$17.3^\circ$\,N, 790--1770\,m) and have the weakest wind aloft of all
candidates (15.0--15.4\,m\,s$^{-1}$), but relative humidity of 54--77\,per cent and
clear-night fractions of only 0.82--0.85. The other five lie on the desert plateau to the
north at the edge of the Rub' al Khali ($18.9^\circ$--$19.2^\circ$\,N, 350--410\,m). They
have the darkest skies of all candidates ($\log_{10}S\approx-1.3$ to $-1.4$) and higher
clear-night fractions (0.86--0.87), but also more aerosol (0.40) and water vapour (20\,mm).
The best site, OMAN-01, is a 1772\,m summit in eastern Dhofar.

All seven candidates in the \emph{United Arab Emirates} lie among the dunes of Al Dhafra in
western Abu Dhabi (110--226\,m), with a near-natural sky (21.91--21.95\,mag\,arcsec$^{-2}$)
and 313--319 clear nights per year, but aerosol optical depths of 0.39--0.41 and water vapour
of 21--22\,mm. The Hajar mountains in the north-east, rising to almost 1900\,m, contain no
candidate. \emph{Kuwait} has two candidates in the west of the country (244--280\,m) and
\emph{Qatar} one in its south-west (32\,m). These are limited by the highest aerosol load of
any candidates in Kuwait (0.44--0.45), by humidity in Qatar (69\,per cent) and, in both, by
sky glow: at 21.67--21.72\,mag\,arcsec$^{-2}$, the artificial component reaches about
30--35\,per cent of the natural background. \emph{Bahrain} is the most constrained case:
no land lies 5\,km from the nearest lit or built-up cell, so the stand-off was relaxed to
obtain candidates. Its best site, BAHRAIN-01, lies in the south of the main island at
$25.91^\circ$\,N, $50.56^\circ$\,E (47\,m). It combines 321 clear nights per year with a
zenith brightness of 19.71\,mag\,arcsec$^{-2}$, about seven times the natural background.
Its suitability ($U=0.389$) is nevertheless higher than that of the two observatories
currently operating in UAE cities (Section~\ref{sec:validation_results}). Its robustness
($\rho=0.22$) is low, because Bahrain's feasible land is so small that its top 5\,per cent
comprises only a few cells, whose order changes with the weights.

\subsection{The GCC on a common scale}\label{sec:res_gcc}

\begin{figure}[t]
\centering
\includegraphics[width=\textwidth]{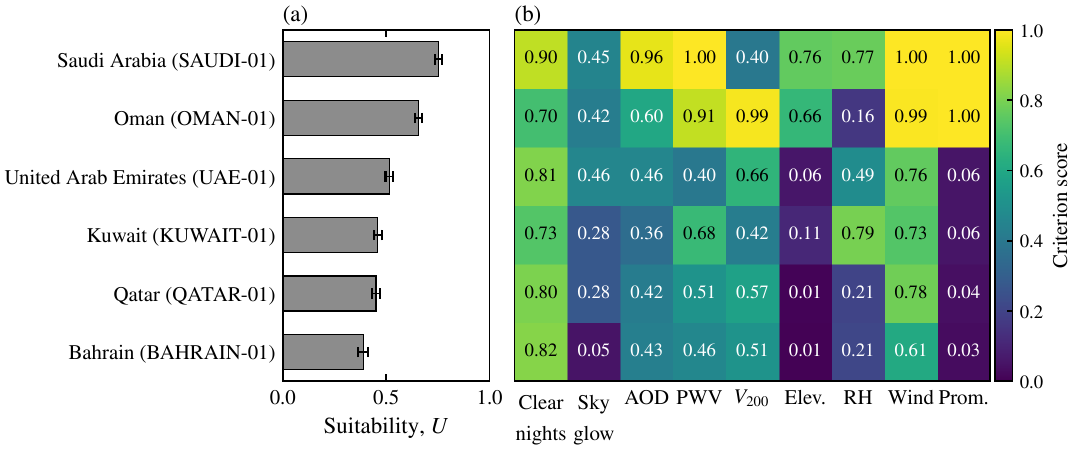}
\caption{Best site in each country: (a) suitability with the standard deviation across the
weight draws; (b) criterion scores ($V_{200}$ denotes the upper-air wind criterion,
evaluated at 250\,hPa).}
\label{fig:gcc_top}
\end{figure}

Because the value-function anchors are fixed, the candidates can be compared directly
between countries. They separate into clear tiers: Saudi Arabia ($U=0.726$--0.754), Oman
(0.613--0.657), the United Arab Emirates (0.494--0.515), Kuwait and Qatar (0.445--0.459) and
Bahrain (0.374--0.389). The best site in each country is described in Table~\ref{tab:best}
and Fig.~\ref{fig:gcc_top}. The Saudi site scores highly on every atmospheric criterion
except the wind aloft. Oman's has the most favourable wind aloft but loses on humidity and
aerosol. The sites in the smaller states are limited by elevation, aerosol and sky glow.

Across the 200 weight draws, the standard deviation of $U$ at the candidates is
0.014--0.025,and all candidates outside Bahrain have $\rho\ge0.83$; the low values in Bahrain reflect the
small number of feasible cells rather than an unstable criterion.

\begin{table}[t]
\caption{Best site in each country. Coordinates and elevation refer to the summit;
$N_\mathrm{clear}$ is the number of clear nights per year, $\mu_\mathrm{sky}$ the modelled
zenith sky brightness (a natural, unpolluted sky corresponds to
22.0\,mag\,arcsec$^{-2}$; smaller values mean a brighter sky) and $k$ the aerosol
extinction.}
\label{tab:best}
\footnotesize
\setlength{\tabcolsep}{4pt}
\begin{tabular*}{\textwidth}{@{\extracolsep\fill}lcrcrrrrrr@{}}
\toprule
Site & Lat., Lon. & Elev. & $U$ & $\rho$ & $N_\mathrm{clear}$ & $\mu_\mathrm{sky}$ & $k$ & PWV & $V_{250}$ \\
 & ($^\circ$) & (m) & & & (yr$^{-1}$) & (mag\,arcsec$^{-2}$) & (mag) & (mm) & (m\,s$^{-1}$) \\
\midrule
SAUDI-01 & 27.52, 36.75 & 1937 & $0.754\pm0.017$ & 1.00 & 333 & 21.95 & 0.18 & 7.7 & 30.0 \\
OMAN-01 & 17.21, 54.86 & 1772 & $0.657\pm0.017$ & 1.00 & 303 & 21.93 & 0.36 & 10.1 & 15.3 \\
UAE-01 & 22.98, 52.84 & 148 & $0.515\pm0.019$ & 1.00 & 319 & 21.95 & 0.43 & 21.2 & 23.6 \\
KUWAIT-01 & 29.19, 46.74 & 280 & $0.459\pm0.020$ & 1.00 & 308 & 21.67 & 0.48 & 15.1 & 29.4 \\
QATAR-01 & 24.59, 51.26 & 32 & $0.451\pm0.021$ & 1.00 & 318 & 21.67 & 0.45 & 18.7 & 25.7 \\
BAHRAIN-01 & 25.91, 50.56 & 47 & $0.389\pm0.025$ & 0.22 & 321 & 19.71 & 0.44 & 19.8 & 27.2 \\
\botrule
\end{tabular*}
\end{table}

\subsection{Seasonal conditions and sky-glow growth}\label{sec:res_seasonal}

Monthly climatologies at the candidates (Appendix~\ref{app:countries}) reveal two seasonal
regimes. In the north of the region, at the Kuwaiti, Qatari and Bahraini candidates, the
cloudy season is winter and spring. Between December and April the clear-night fraction falls
to 0.70--0.90 and the subtropical jet raises the wind at 250\,hPa to 38--56\,m\,s$^{-1}$. From
June to October the sky is almost cloud-free (0.80--1.00) but dusty, with aerosol extinction
of up to 0.65\,mag per airmass. In the south the cloudy season is the summer monsoon. At the
Dhofar candidates the clear-night fraction drops to 0.47 in July and 0.69 in August, with
extinction up to 0.73\,mag per airmass and relative humidity near 80\,per cent. The Omani
plateau and Emirati candidates show the same dip in weaker form (0.56 and 0.70 in July).
From October to March, by contrast, the Dhofar candidates combine clear-night fractions of
0.88--0.96 with extinction of 0.16--0.26\,mag per airmass, 7.6--12.7\,mm of water vapour and
winds of only 7--21\,m\,s$^{-1}$ at 250\,hPa.

The north-western Saudi candidates remain clear in every month (0.85--0.97). Their winter
brings the cleanest air of any candidates, with an extinction of 0.10--0.11\,mag per
airmass and 4.5--5.6\,mm of water vapour in December--February, but also the strongest jet
(43--53\,m\,s$^{-1}$). In summer the wind aloft falls to 6--16\,m\,s$^{-1}$ and the
clear-night fraction rises to 0.91--0.97, at the cost of more aerosol (0.17--0.28\,mag per
airmass) and water vapour (9--13\,mm). Summing the daily cloud mask gives 313--341 clear
nights per year at these candidates, consistent with the 323--337 derived from the annual
composites, which use an independent cloud product.

The national median growth of the sky-glow index lies between 0.3 and 1.0\,per cent per
year, and at the candidates between $-0.7$ and $+2.5$\,per cent per year. Over ten years
this changes their suitability by $-0.005$ to $+0.001$, less than the spread due to the
weights. Because VIIRS is insensitive to the blue emission of white LEDs, these rates are
lower limits \citep{Kyba2017,Kyba2023}.
\section{Validation}\label{sec:validation_results}

\begin{figure}[t]
\centering
\includegraphics[width=\textwidth]{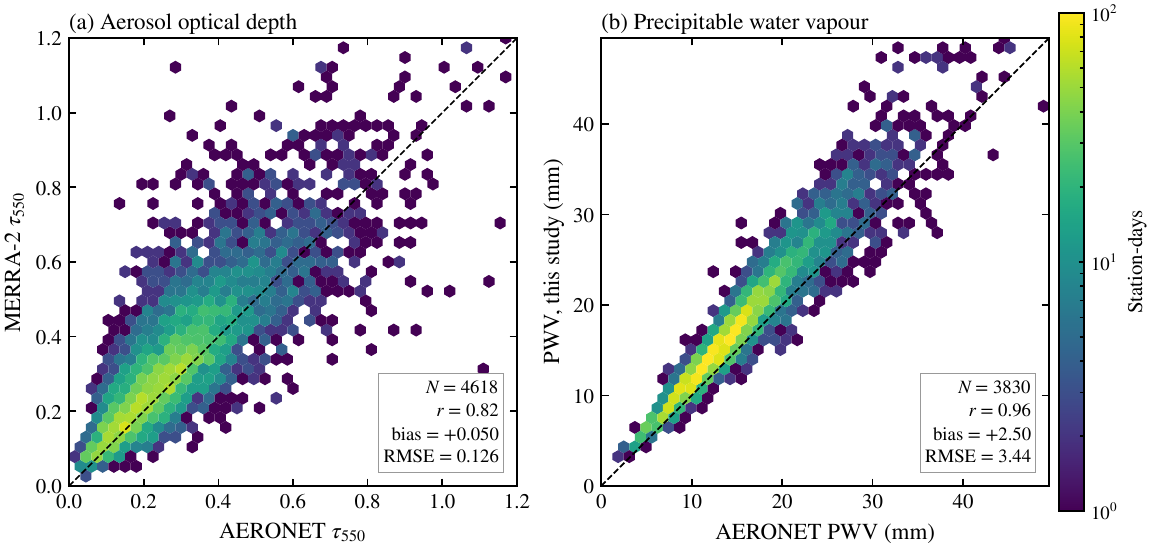}
\caption{Day-matched comparison with AERONET at all GCC stations, 2021--2025: (a) aerosol
optical depth at 550\,nm from MERRA-2 and (b) precipitable water vapour. Colours give the
number of station-days per hexagon; the dashed line is the 1:1 relation.}
\label{fig:aeronet_daily}
\end{figure}

\textit{Aerosol and water vapour.} Nine AERONET records at seven locations provided 4644
station-days in 2021--2025. MERRA-2 matches 4618 of them with $r=0.82$, a bias of $+0.050$
and an RMSE of 0.126 (Fig.~\ref{fig:aeronet_daily}a). The MAIAC retrieval was tested in the
same way and rejected: it underestimates the aerosol optical depth (bias $-0.115$), and its
retrieval rate falls from 93\,per cent on days with $\tau_{550}<0.2$ to 58\,per cent on days
above 0.6, so that it misses the dusty days. The station means confirm the bias of MERRA-2
($+0.070$, RMSE 0.085). This bias raises the modelled extinction by about 0.05\,mag per
airmass everywhere, which leaves the ranking essentially unchanged. The water vapour layer
agrees closely with AERONET ($r=0.96$, bias $+2.5$\,mm, RMSE 3.4\,mm; Fig.~\ref{fig:aeronet_daily}b).

\textit{Clear-night fraction.} National mean differences between VIIRS and the independent
PATMOS-x record lie between $-0.03$ and $+0.05$. Spatially, the records agree in Oman
($r=0.76$) and, against ERA5, in Saudi Arabia ($r=0.85$). In the smaller states the
correlations are weak, because the fraction varies there by only a few hundredths, too
little for the coarser records to resolve. The largest difference is at the Saudi
candidates, where VIIRS exceeds PATMOS-x by 0.13. Adopting the PATMOS-x values would lower
their suitability by about 0.08, which would still leave them at the top of the GCC.

\textit{Sky brightness.} The regression on the World Atlas \citep{Falchi2016} over
$3\times10^5$ GCC land cells gives $r^2=0.87$ and a scatter of 0.36\,dex. Because a fixed
natural background of 22.0\,mag\,arcsec$^{-2}$ is assumed, values within a few hundredths of
22.0 indicate an artificial contribution of a few per cent.

\begin{figure}[t]
\centering
\includegraphics[width=0.8\textwidth]{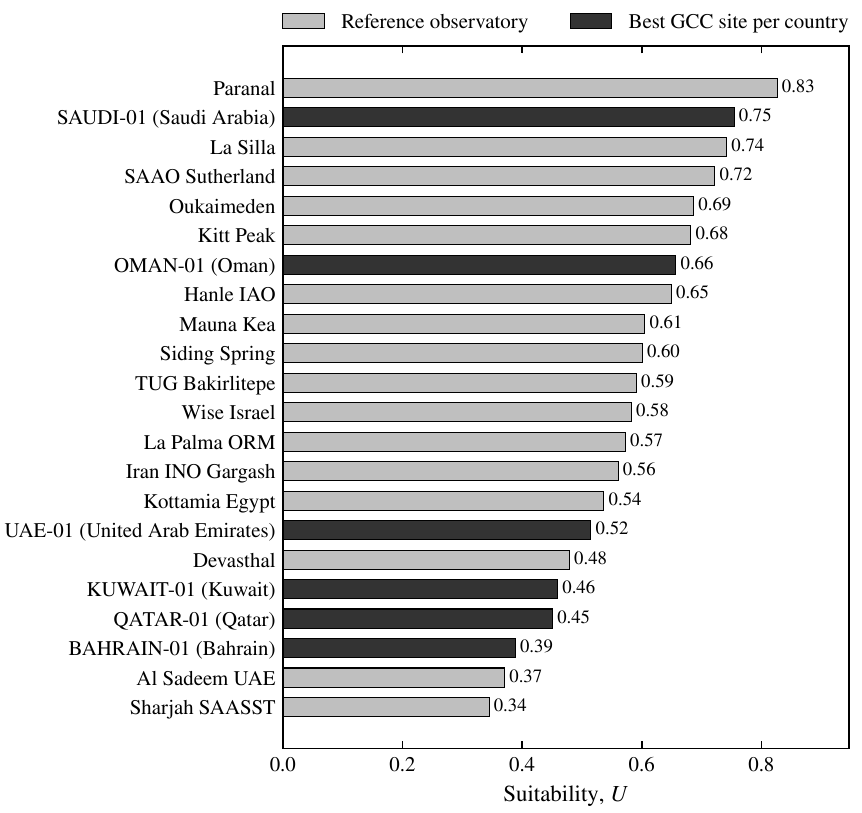}
\caption{Suitability of sixteen established observatories (grey) and of the best site in
each GCC state (black), computed with identical criteria, value functions and weights.}
\label{fig:benchmarks}
\end{figure}

\textit{Reference observatories.} Applied to sixteen established observatories, the
procedure reproduces the expected ordering (Fig.~\ref{fig:benchmarks};
Table~\ref{tab:benchmarks}). Paranal scores highest ($U=0.826$), followed by La Silla
(0.742) and Sutherland (0.722), and the two urban observatories, Al Sadeem (0.371) and
Sharjah (0.345), score lowest. SAUDI-01 (0.754) falls between Paranal and La Silla, owing to
a higher clear-night fraction than La Silla (0.91 against 0.84) despite more aerosol (0.17
against 0.05) and water vapour (7.7 against 5.2\,mm). OMAN-01 (0.657) falls between Kitt
Peak and Hanle, and UAE-01 (0.515) between Kottamia and Devasthal. Mauna Kea (0.50) and La
Palma (0.58) have low clear-night fractions because their summits lie above a marine
inversion whose cloud the satellite mask cannot separate from cloud above the summit. This
limitation does not apply to the inland desert sites studied here. Published ground-based
fractions for five observatories are higher than ours by 0.11 on average, but they differ in
definition and period, so the comparison is not like for like.

\section{Discussion}\label{sec:discussion}

The analysis identifies north-western Saudi Arabia as the region's prime area for optical
astronomy. Its highlands combine the clearest, driest and darkest skies of the GCC with
elevations near 2000\,m, and on the criteria measured here its best summits rank with
established southern-hemisphere sites. The site chosen for AlUla Manara \citep{Lombardi2025}, after a separate selection process,
lies only about 30\,km from two of our candidates, which supports the result. Oman offers the complementary case. The Dhofar mountains lie south of the jet and have the
weakest winds aloft in the region, but the summer monsoon makes July and August largely
unusable and raises the annual humidity and aerosol load. Outside the monsoon, from October
to March, they combine clear skies and low extinction with winds aloft of only
7--21\,m\,s$^{-1}$, in the very months when the Saudi highlands lie under a
43--53\,m\,s$^{-1}$ jet. The two regions are therefore complementary in season as well as in criteria, and a campaign in Dhofar would test whether its winter seeing exceeds that of the
Saudi highlands. The desert plateau north of Dhofar has the darkest skies of all candidates,
at the cost of low elevation and a higher aerosol load.

In the United Arab Emirates, Kuwait and Qatar the best sites reach $U=0.45$--0.52,
comparable to Kottamia and Devasthal. They are limited by elevation, aerosol and, in Kuwait
and Qatar, sky glow. Such sites are not suited to a large research telescope but are well
suited to robotic telescopes for time-domain photometry and to education, for which the
region's longitude and satellite connectivity are the relevant advantages. They also improve
markedly on current practice: UAE-01, about 220\,km from Abu Dhabi, is modelled 2.5\,mag (a
factor of ten in sky background) darker than Al Sadeem. In Bahrain, where light pollution
reaches every part of the country, BAHRAIN-01 is the best available location. It is
suitable for bright targets, photometry of bright stars, education and outreach, the same
uses served by the existing urban observatories, which it outscores. As for every site in
this study, its assessment rests on satellite and reanalysis data alone, and on-site sky
brightness measurements would be the first step towards using it.

Several limitations bear on these results. Seeing is represented only by the upper-air
wind, which cannot replace measurements of the turbulence profile
\citep{OsbornSarazin2018}. The clear-night fraction refers to a single overpass near 01:30
local time. MERRA-2 cannot resolve individual summits, and because aerosol decreases with
height it probably overestimates the extinction at the mountain candidates. The water vapour
refers to daytime overpasses, and the sky-glow growth is a lower limit. Finally, 23 of the
32 candidates lie inside protected areas \citep{WDPA}, which complicates construction but
also offers a basis for dark-sky protection. The candidates provide a short list for ground
campaigns with seeing monitors, sky-quality meters and all-sky cameras
\citep{Schoeck2009,Vernin2011}. We suggest starting at the north-western Saudi group
(SAUDI-01 to SAUDI-05), at OMAN-01 and OMAN-03, and at UAE-01 as the most accessible site.

\section{Conclusions}\label{sec:conclusions}

We have carried out a uniform search for optical observatory sites across the six GCC states
on a $15\arcsec$ grid using only open satellite and reanalysis data, with sky glow propagated
over 300\,km and every input layer tested against independent observations. The ranking is
insensitive to the weights, the aerosol layer is supported by more than 4600 station-days of
sun-photometer data, and sixteen established observatories are ranked in the expected order.
The best locations lie in the north-western highlands of Saudi Arabia, where summits near
2000\,m combine about 335 clear nights per year with a natural sky background and low
aerosol and water vapour, ranking between Paranal and La Silla on the criteria measured.
Oman offers a distinct second option: outside the summer monsoon, its Dhofar mountains
combine clear skies and low extinction with the weakest winds aloft in the region, in the
months when the Saudi highlands lie under the subtropical jet. The United Arab Emirates,
Kuwait and Qatar contain sites suitable for small and robotic telescopes, far darker than the
region's existing observatories. Bahrain's best site, although affected by sky glow,
outscores the region's urban observatories and can serve education and bright-target work.
These results define where on-site seeing campaigns should begin. The suitability maps and
all candidate sites can be explored in an interactive map at
\url{https://wathela.github.io/gcc-observatory-sites/}.
\backmatter

\bmhead{Supplementary information}
Online Resource~1 contains, for each country, maps of the nine criteria, suitability,
robustness and sky-glow outlook; the criterion scores, horizon profiles, 30\,m terrain and
Sentinel-2 views of every candidate; and monthly climatologies at the candidates.

\bmhead{Acknowledgements}
This research was supported in part by the High-Performance Computing (HPC) environment at the American University of Sharjah. The authors acknowledge the AUS-HPC team for providing the computational infrastructure and technical support.

\section*{Declarations}

\bmhead{Funding}
This work was supported by the American University of Sharjah through the Faculty Research Grant FRG25-C-S88.

\bmhead{Competing interests}
The authors declare no competing interests.

\bmhead{Data availability}
All input data are publicly available from the providers cited in Table~\ref{tab:data}. The
derived layers and candidate tables are available from the corresponding author on
reasonable request.

\bmhead{Author contributions}
W.A. conceived and designed the study, developed the analysis pipeline, carried out the full analysis, produced the figures and wrote the manuscript. T.B. and N.G. reviewed the manuscript and provided comments for improving the text and results. All authors read and approved the final manuscript.
\begin{appendices}

\section{Candidate sites and reference observatories}\label{app:sites}

Table~\ref{tab:allsites} lists all candidates on the common GCC scale and
Table~\ref{tab:benchmarks} gives the corresponding values for the reference observatories.
Appendix~\ref{app:countries} presents, country by country, the criterion scores of the
candidates, Sentinel-2 views around their summits and the sky-glow outlook.

\begin{sidewaystable}
\caption{All candidate sites on the common GCC scale. Coordinates and elevation refer to the
summit; $\sigma_U$ is the Monte Carlo standard deviation, $f_\mathrm{clear}$ the clear-night
fraction, $\mu_\mathrm{sky}$ the zenith brightness (mag\,arcsec$^{-2}$) and P a location
inside a protected area.}
\label{tab:allsites}
\footnotesize
\setlength{\tabcolsep}{3pt}
\begin{tabular*}{\textheight}{@{\extracolsep\fill}rlrrrrrrrrrrrrrc@{}}
\toprule
\# & Site & Lat. & Lon. & Elev. & $U$ & $\sigma_U$ & $\rho$ & $f_\mathrm{clear}$ & $N_\mathrm{clear}$ & $\mu_\mathrm{sky}$ & $\tau_{550}$ & PWV & $V_{250}$ & RH & P \\
 & & ($^\circ$) & ($^\circ$) & (m) & & & & & (yr$^{-1}$) & & & (mm) & (m\,s$^{-1}$) & (\%) & \\
\midrule
1 & SAUDI-01 & 27.517 & 36.753 & 1937 & 0.754 & 0.017 & 1.00 & 0.91 & 333 & 21.95 & 0.17 & 7.7 & 30.0 & 38 & Y \\
2 & SAUDI-02 & 27.162 & 36.761 & 2001 & 0.754 & 0.017 & 1.00 & 0.92 & 336 & 21.96 & 0.17 & 8.2 & 29.9 & 38 & Y \\
3 & SAUDI-03 & 27.472 & 37.137 & 1750 & 0.753 & 0.015 & 1.00 & 0.92 & 335 & 21.97 & 0.17 & 8.2 & 30.0 & 38 & Y \\
4 & SAUDI-04 & 27.780 & 36.452 & 1819 & 0.751 & 0.018 & 1.00 & 0.92 & 337 & 21.94 & 0.17 & 7.6 & 30.1 & 37 & Y \\
5 & SAUDI-05 & 27.240 & 37.503 & 1825 & 0.751 & 0.015 & 1.00 & 0.91 & 333 & 21.97 & 0.18 & 8.0 & 29.8 & 38 & Y \\
6 & SAUDI-06 & 26.549 & 37.178 & 1681 & 0.744 & 0.016 & 1.00 & 0.91 & 334 & 21.96 & 0.18 & 8.9 & 29.5 & 38 & N \\
7 & SAUDI-07 & 27.717 & 36.191 & 1447 & 0.735 & 0.018 & 1.00 & 0.92 & 337 & 21.94 & 0.17 & 8.7 & 30.1 & 38 & Y \\
8 & SAUDI-08 & 25.660 & 39.970 & 2092 & 0.729 & 0.014 & 1.00 & 0.89 & 323 & 21.95 & 0.22 & 8.1 & 28.6 & 33 & Y \\
9 & SAUDI-09 & 27.037 & 37.560 & 1655 & 0.728 & 0.016 & 1.00 & 0.90 & 330 & 21.96 & 0.18 & 8.2 & 29.7 & 39 & Y \\
10 & SAUDI-10 & 28.959 & 35.578 & 1634 & 0.726 & 0.018 & 0.99 & 0.92 & 337 & 21.94 & 0.17 & 8.6 & 30.4 & 43 & Y \\
11 & OMAN-01 & 17.206 & 54.856 & 1772 & 0.657 & 0.017 & 1.00 & 0.83 & 303 & 21.93 & 0.33 & 10.1 & 15.3 & 71 & Y \\
12 & OMAN-02 & 17.275 & 55.126 & 1580 & 0.648 & 0.015 & 1.00 & 0.82 & 300 & 21.95 & 0.34 & 10.4 & 15.3 & 68 & Y \\
13 & OMAN-03 & 18.933 & 52.212 & 407 & 0.630 & 0.018 & 1.00 & 0.87 & 317 & 21.98 & 0.40 & 19.8 & 17.5 & 34 & Y \\
14 & OMAN-04 & 19.051 & 52.461 & 368 & 0.627 & 0.019 & 1.00 & 0.87 & 320 & 21.98 & 0.40 & 19.7 & 17.8 & 34 & Y \\
15 & OMAN-05 & 16.828 & 53.152 & 1302 & 0.620 & 0.016 & 0.93 & 0.82 & 301 & 21.95 & 0.32 & 12.5 & 15.0 & 74 & Y \\
16 & OMAN-06 & 18.877 & 52.622 & 380 & 0.620 & 0.017 & 1.00 & 0.86 & 314 & 21.98 & 0.40 & 19.3 & 17.4 & 35 & Y \\
17 & OMAN-07 & 19.135 & 52.689 & 347 & 0.619 & 0.018 & 1.00 & 0.87 & 316 & 21.98 & 0.41 & 19.8 & 17.9 & 35 & Y \\
18 & OMAN-08 & 17.182 & 52.946 & 792 & 0.615 & 0.015 & 1.00 & 0.84 & 308 & 21.97 & 0.32 & 15.5 & 15.4 & 54 & Y \\
19 & OMAN-09 & 19.050 & 52.958 & 358 & 0.614 & 0.018 & 1.00 & 0.86 & 315 & 21.98 & 0.40 & 20.1 & 17.7 & 36 & Y \\
20 & OMAN-10 & 17.044 & 53.680 & 1220 & 0.613 & 0.018 & 0.83 & 0.85 & 310 & 21.88 & 0.33 & 12.5 & 15.2 & 77 & Y \\
21 & UAE-01 & 22.985 & 52.837 & 148 & 0.515 & 0.019 & 1.00 & 0.87 & 319 & 21.95 & 0.39 & 21.2 & 23.6 & 53 & N \\
22 & UAE-02 & 22.915 & 53.081 & 157 & 0.505 & 0.018 & 1.00 & 0.86 & 313 & 21.95 & 0.39 & 21.1 & 23.4 & 53 & N \\
23 & UAE-03 & 23.110 & 52.567 & 116 & 0.501 & 0.018 & 1.00 & 0.86 & 314 & 21.95 & 0.40 & 21.3 & 23.8 & 54 & N \\
24 & UAE-04 & 23.305 & 52.608 & 109 & 0.498 & 0.019 & 1.00 & 0.87 & 317 & 21.94 & 0.39 & 21.4 & 24.0 & 59 & N \\
25 & UAE-05 & 23.230 & 52.809 & 139 & 0.496 & 0.018 & 1.00 & 0.86 & 313 & 21.94 & 0.39 & 21.2 & 24.0 & 57 & N \\
26 & UAE-06 & 23.158 & 53.062 & 180 & 0.494 & 0.017 & 0.99 & 0.86 & 313 & 21.93 & 0.39 & 21.1 & 23.9 & 57 & N \\
27 & UAE-07 & 22.770 & 54.509 & 226 & 0.494 & 0.018 & 0.88 & 0.86 & 314 & 21.91 & 0.41 & 21.9 & 23.1 & 48 & Y \\
28 & KUWAIT-01 & 29.191 & 46.741 & 280 & 0.459 & 0.020 & 1.00 & 0.84 & 308 & 21.67 & 0.44 & 15.1 & 29.4 & 36 & Y \\
29 & QATAR-01 & 24.585 & 51.260 & 32 & 0.451 & 0.021 & 1.00 & 0.87 & 318 & 21.67 & 0.41 & 18.7 & 25.7 & 69 & Y \\
30 & KUWAIT-02 & 29.397 & 46.887 & 244 & 0.445 & 0.019 & 1.00 & 0.82 & 300 & 21.72 & 0.45 & 15.2 & 29.4 & 37 & Y \\
31 & BAHRAIN-01 & 25.913 & 50.559 & 47 & 0.389 & 0.025 & 0.22 & 0.88 & 321 & 19.71 & 0.41 & 19.8 & 27.2 & 68 & N \\
32 & BAHRAIN-02 & 26.113 & 50.521 & 60 & 0.374 & 0.024 & 0.00 & 0.86 & 316 & 16.31 & 0.40 & 19.4 & 27.4 & 69 & N \\
\botrule
\end{tabular*}
\end{sidewaystable}

\begin{table}[htbp]
\caption{Criterion values and suitability at the reference observatories, computed as for
the GCC candidates; $\mu_\mathrm{sky}$ in mag\,arcsec$^{-2}$.}
\label{tab:benchmarks}
\footnotesize
\setlength{\tabcolsep}{3pt}
\begin{tabular*}{\textwidth}{@{\extracolsep\fill}lrrrrrrrrrr@{}}
\toprule
Observatory & Lat. & Lon. & Elev. & $U$ & $f_\mathrm{clear}$ & $\mu_\mathrm{sky}$ & $\tau_{550}$ & PWV & $V_{250}$ & RH \\
 & ($^\circ$) & ($^\circ$) & (m) & & & & & (mm) & (m\,s$^{-1}$) & (\%) \\
\midrule
Paranal & $-24.63$ & $-70.40$ & 2640 & 0.826 & 0.92 & 21.98 & 0.08 & 4.2 & 29.5 & 55 \\
La Silla & $-29.26$ & $-70.73$ & 2408 & 0.742 & 0.84 & 21.98 & 0.05 & 5.2 & 33.8 & 47 \\
SAAO Sutherland & $-32.38$ & 20.81 & 1764 & 0.722 & 0.84 & 21.98 & 0.06 & 6.8 & 32.5 & 59 \\
Oukaimeden & 31.19 & $-7.87$ & 2937 & 0.687 & 0.77 & 21.84 & 0.14 & 5.6 & 22.2 & 62 \\
Kitt Peak & 31.96 & $-111.60$ & 2090 & 0.682 & 0.75 & 21.93 & 0.09 & 8.1 & 26.2 & 23 \\
Hanle IAO & 32.78 & 78.96 & 4509 & 0.650 & 0.68 & 21.98 & 0.06 & 2.7 & 29.7 & 60 \\
Mauna Kea & 19.82 & $-155.47$ & 4204 & 0.605 & 0.50 & 21.97 & 0.06 & 3.0 & 21.0 & 63 \\
Siding Spring & $-31.27$ & 149.06 & 1163 & 0.601 & 0.70 & 21.98 & 0.08 & 12.8 & 34.7 & 72 \\
TUG Bak\i rl\i tepe & 36.82 & 30.34 & 2542 & 0.591 & 0.69 & 21.60 & 0.17 & 6.2 & 25.7 & 74 \\
Wise & 30.60 & 34.77 & 892 & 0.583 & 0.90 & 21.54 & 0.22 & 12.4 & 30.1 & 65 \\
La Palma ORM & 28.75 & $-17.88$ & 2421 & 0.573 & 0.58 & 21.96 & 0.16 & 6.0 & 20.3 & 78 \\
INO Gargash & 33.67 & 51.32 & 3592 & 0.560 & 0.62 & 21.78 & 0.19 & 4.1 & 29.3 & 46 \\
Kottamia & 29.93 & 31.83 & 480 & 0.537 & 0.93 & 20.37 & 0.22 & 15.3 & 30.2 & 60 \\
Devasthal & 29.36 & 79.68 & 2424 & 0.479 & 0.60 & 21.70 & 0.29 & 7.1 & 29.8 & 87 \\
Al Sadeem & 24.17 & 54.67 & 71 & 0.371 & 0.84 & 19.47 & 0.39 & 23.1 & 25.1 & 68 \\
Sharjah SAASST & 25.28 & 55.47 & 44 & 0.345 & 0.82 & 16.41 & 0.37 & 24.3 & 26.1 & 75 \\
\botrule
\end{tabular*}
\end{table}
\clearpage

\section{Country details}\label{app:countries}

For each country, the figures show the criterion scores of the candidates (the last column
is the suitability $U$); the Sentinel-2 true-colour view around each summit (triangles);
(a) the number of clear nights per year, (b) the growth rate of the sky-glow index between
the earliest and latest VIIRS composites and (c) the change in suitability projected over
ten years at that rate; and, for each month, the number of clear nights, the aerosol
extinction (MERRA-2) and the precipitable water vapour at each candidate.

\subsection{Saudi Arabia}\label{app:saudi}

\begin{figure}[H]\centering
\includegraphics[width=0.90\textwidth]{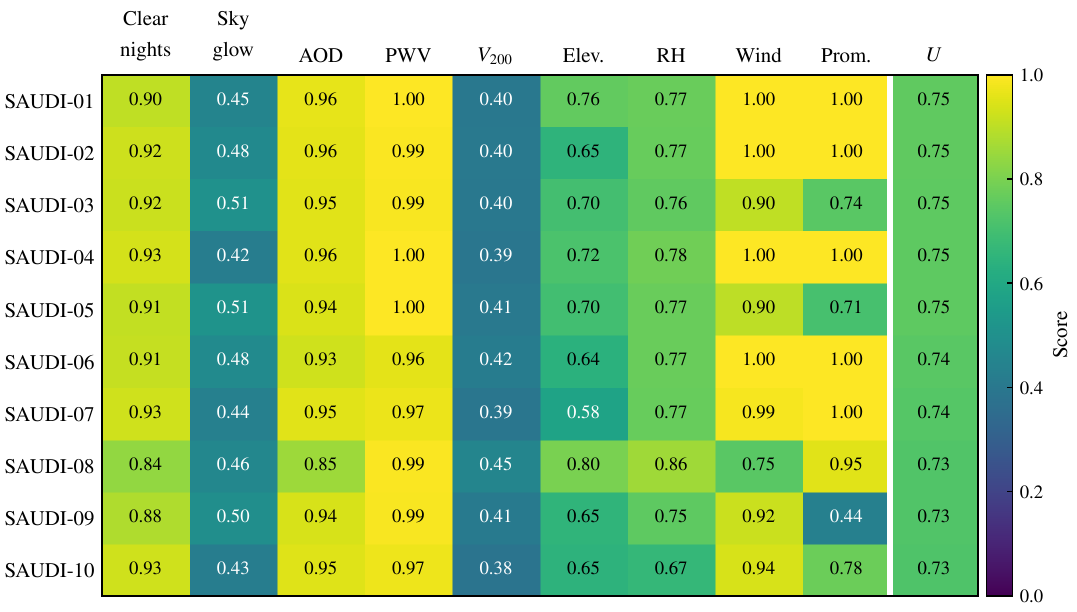}
\caption{Criterion scores of the Saudi candidates.}\label{fig:scores_saudi}
\end{figure}
\begin{figure}[H]\centering
\includegraphics[width=0.85\textwidth]{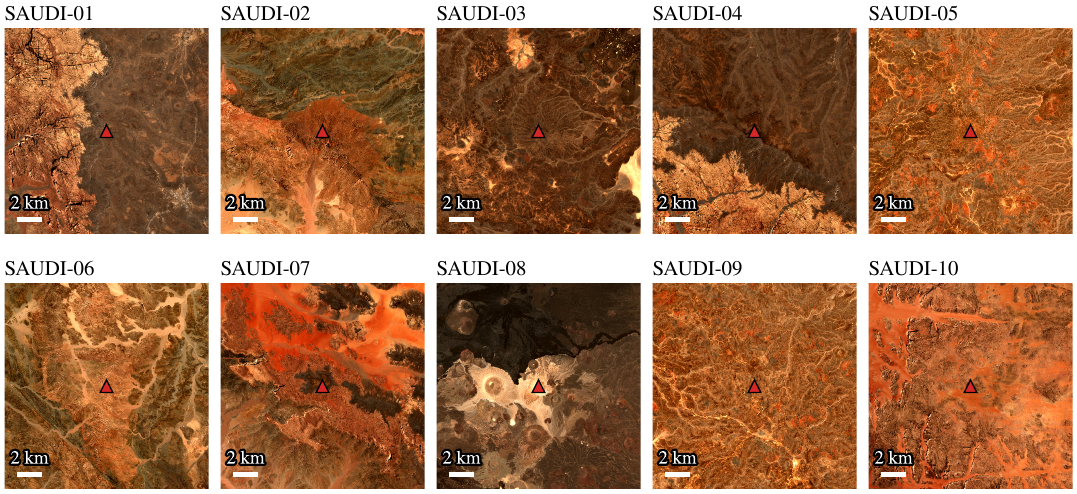}
\caption{Sentinel-2 views around the Saudi candidates.}\label{fig:s2_saudi}
\end{figure}
\begin{figure}[H]\centering
\includegraphics[width=\textwidth]{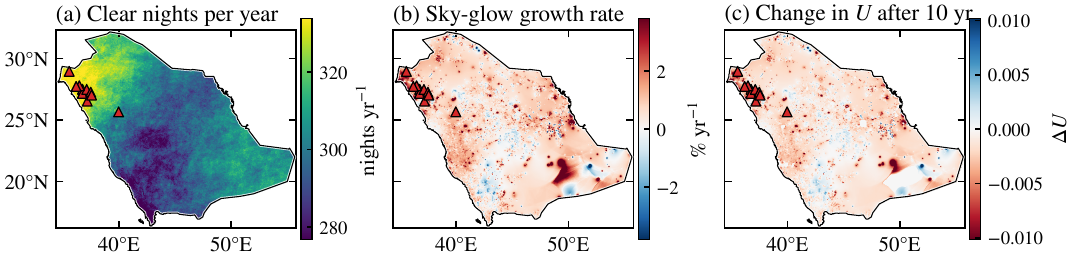}
\caption{Clear nights, sky-glow growth and projected change in suitability for Saudi Arabia.}\label{fig:out_saudi}
\end{figure}
\begin{figure}[H]\centering
\includegraphics[width=0.80\textwidth]{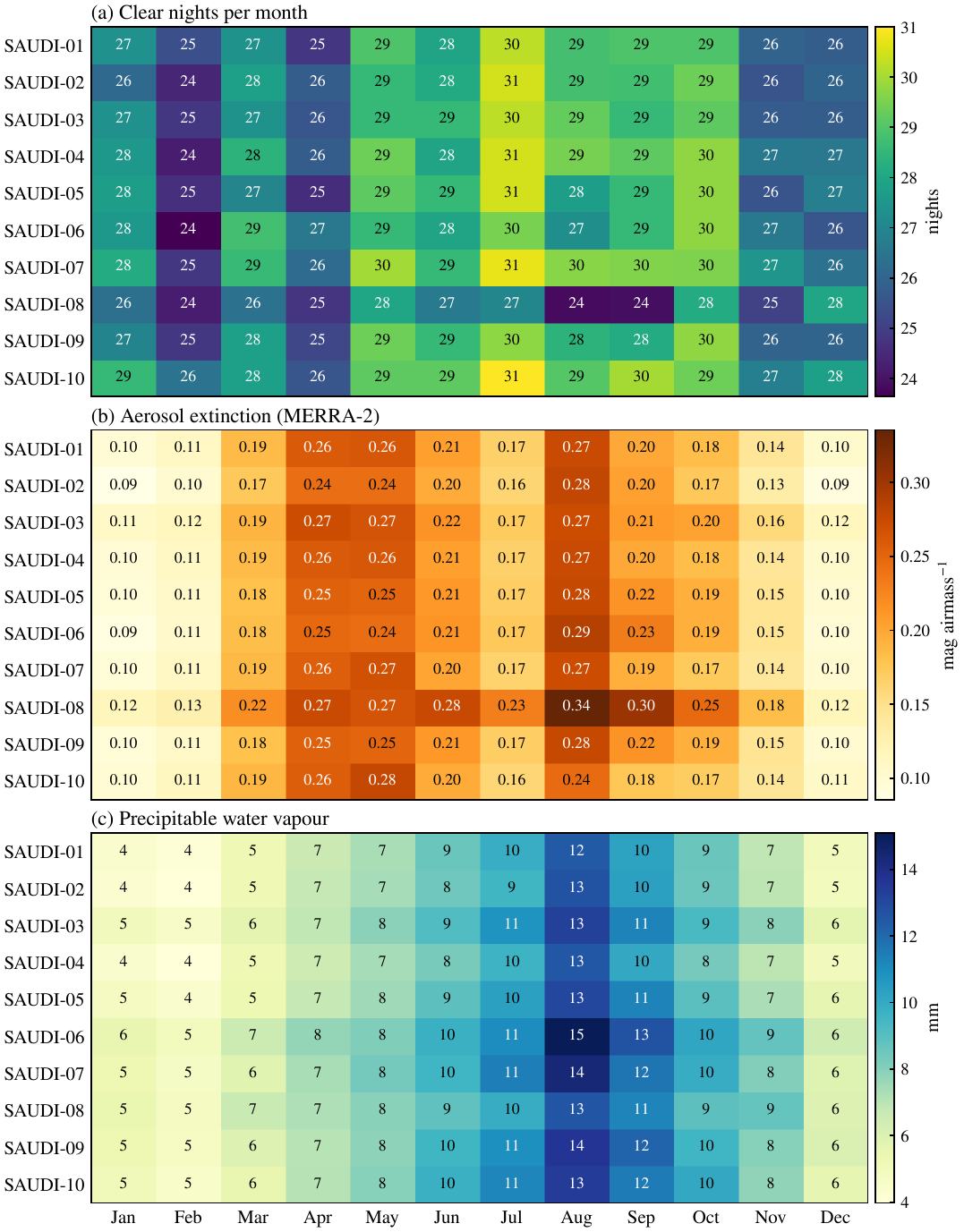}
\caption{Monthly clear nights, aerosol extinction and water vapour at the Saudi candidates.}\label{fig:sea_saudi}
\end{figure}
\clearpage

\subsection{Oman}\label{app:oman}

\begin{figure}[H]\centering
\includegraphics[width=1.0\textwidth]{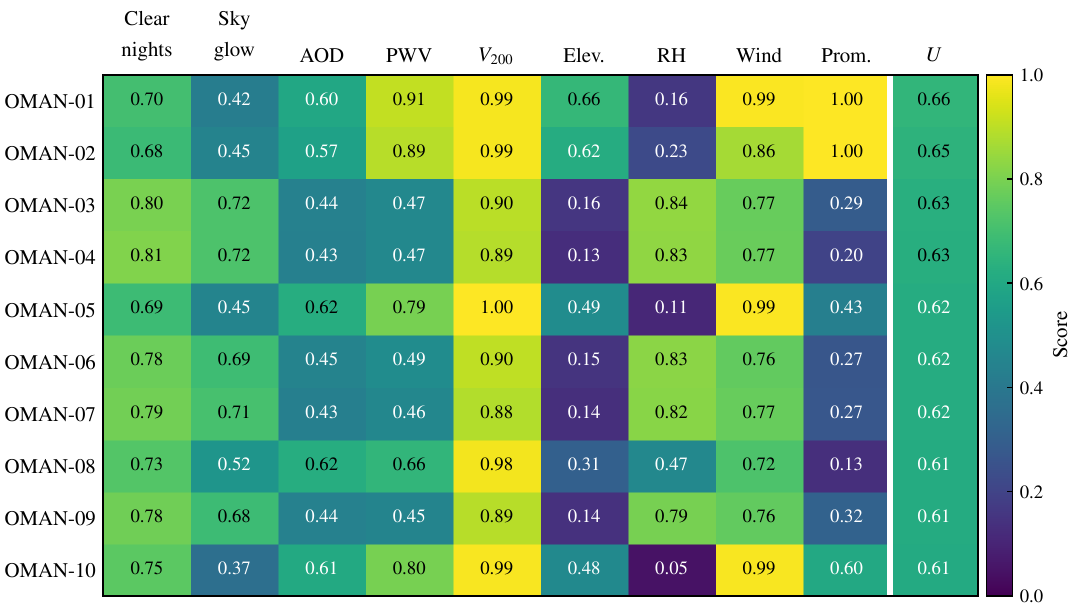}
\caption{Criterion scores of the Omani candidates.}\label{fig:scores_oman}
\end{figure}
\begin{figure}[H]\centering
\includegraphics[width=1.0\textwidth]{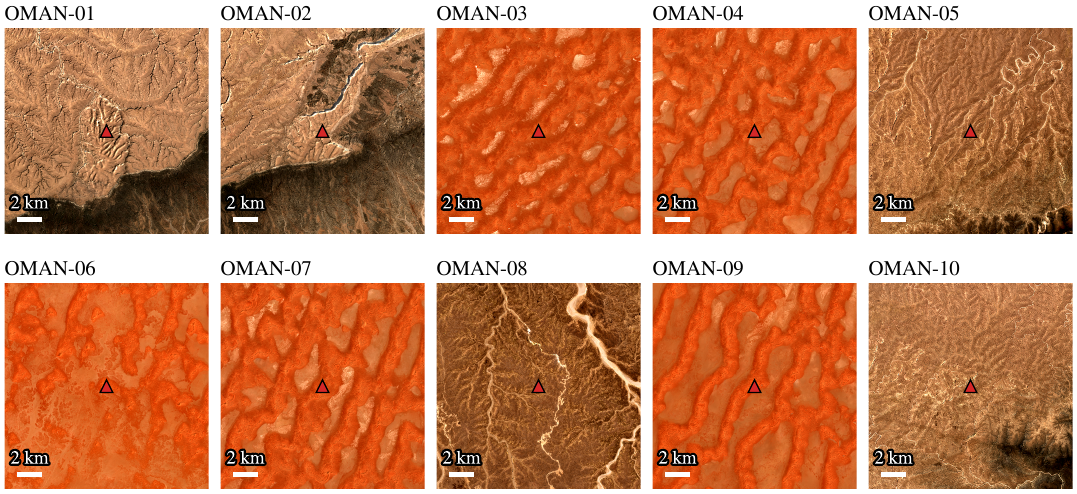}
\caption{Sentinel-2 views around the Omani candidates.}\label{fig:s2_oman}
\end{figure}
\begin{figure}[H]\centering
\includegraphics[width=0.8\textwidth]{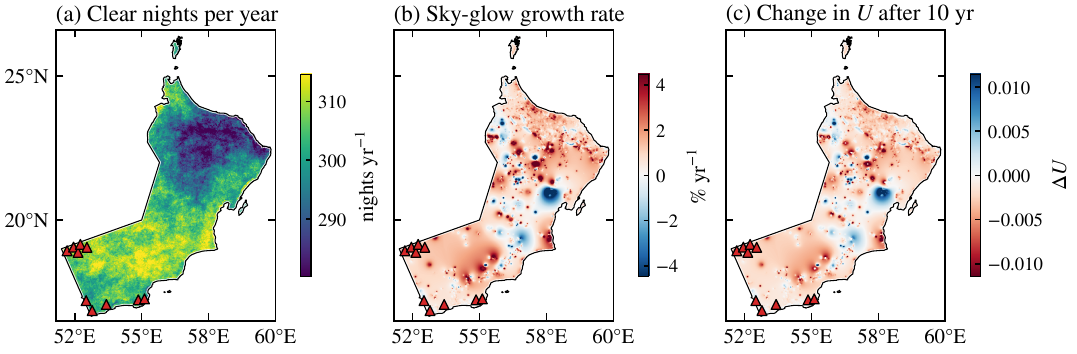}
\caption{Clear nights, sky-glow growth and projected change in suitability for Oman.}\label{fig:out_oman}
\end{figure}
\begin{figure}[H]\centering
\includegraphics[width=0.80\textwidth]{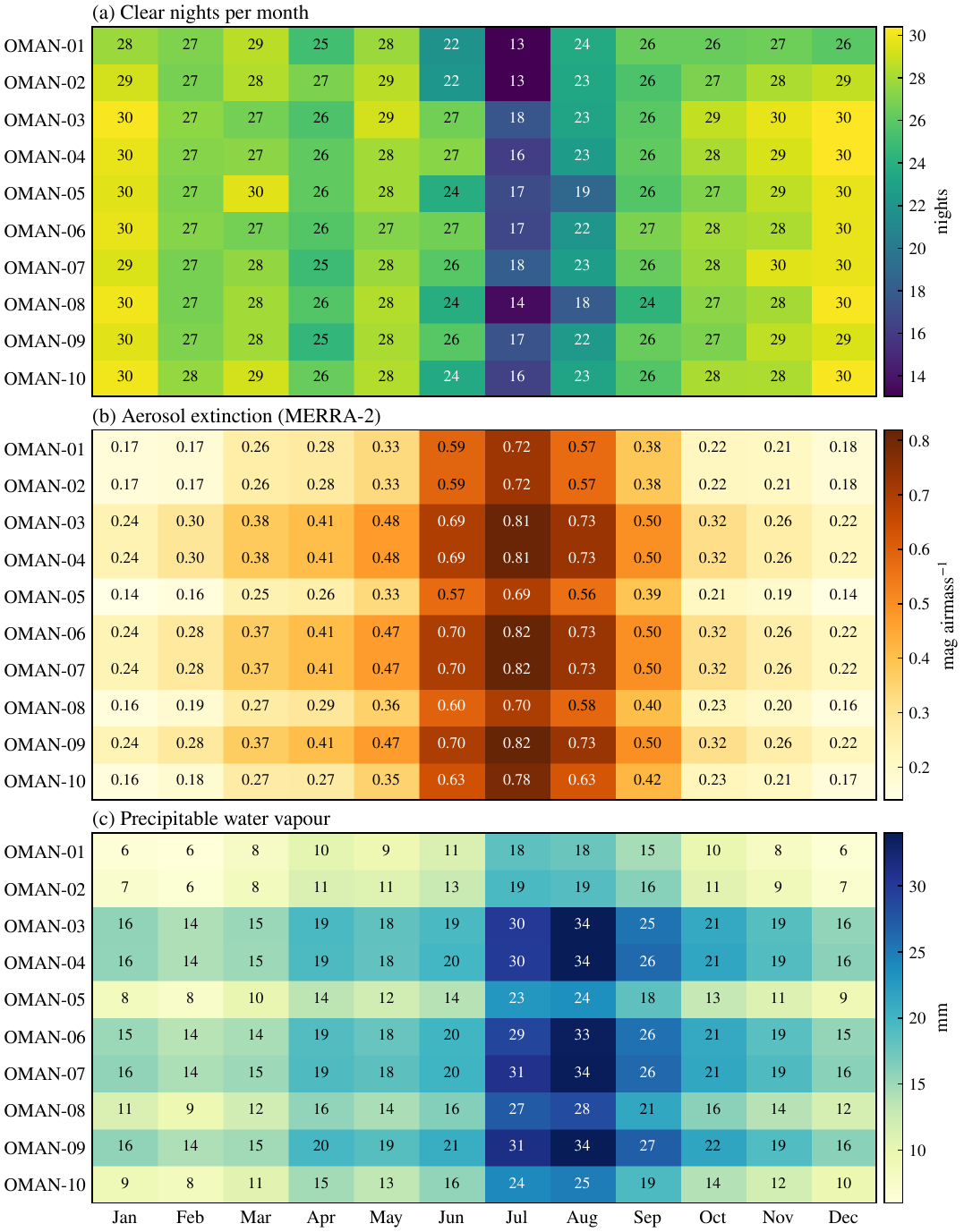}
\caption{Monthly clear nights, aerosol extinction and water vapour at the Omani candidates;
OMAN-01, -02, -05, -08 and -10 lie in the Dhofar mountains, the others on the plateau to the north.}\label{fig:sea_oman}
\end{figure}
\clearpage

\subsection{United Arab Emirates}\label{app:uae}

\begin{figure}[H]\centering
\includegraphics[width=0.85\textwidth]{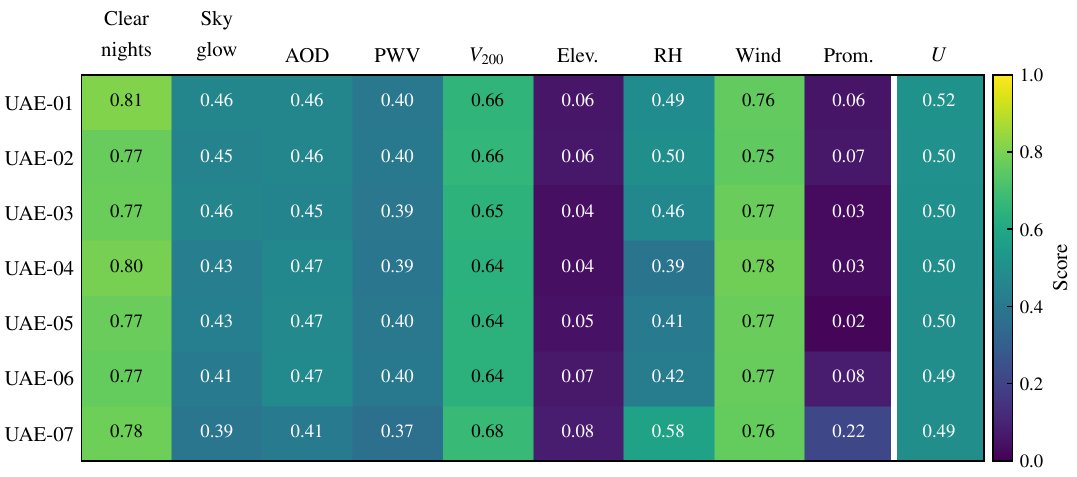}
\caption{Criterion scores of the Emirati candidates.}\label{fig:scores_uae}
\end{figure}
\begin{figure}[H]\centering
\includegraphics[width=0.90\textwidth]{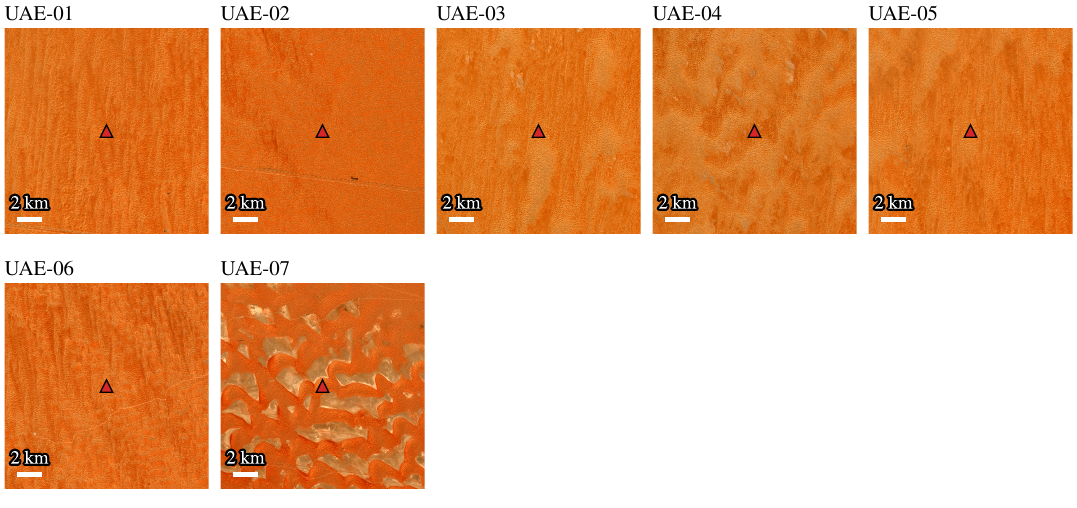}
\caption{Sentinel-2 views around the Emirati candidates.}\label{fig:s2_uae}
\end{figure}
\begin{figure}[H]\centering
\includegraphics[width=\textwidth]{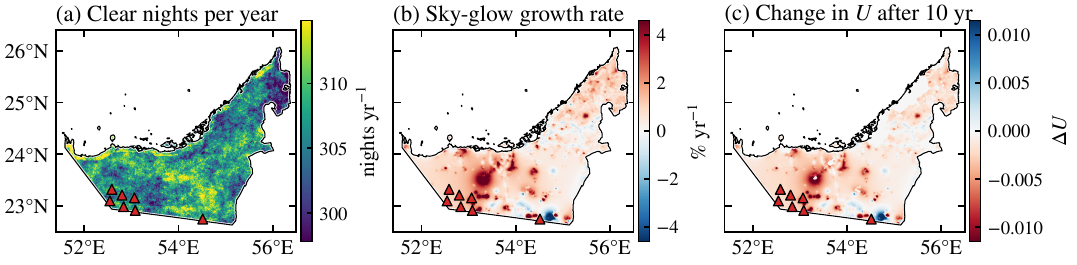}
\caption{Clear nights, sky-glow growth and projected change in suitability for the United Arab Emirates.}\label{fig:out_uae}
\end{figure}
\begin{figure}[H]\centering
\includegraphics[width=1.0\textwidth]{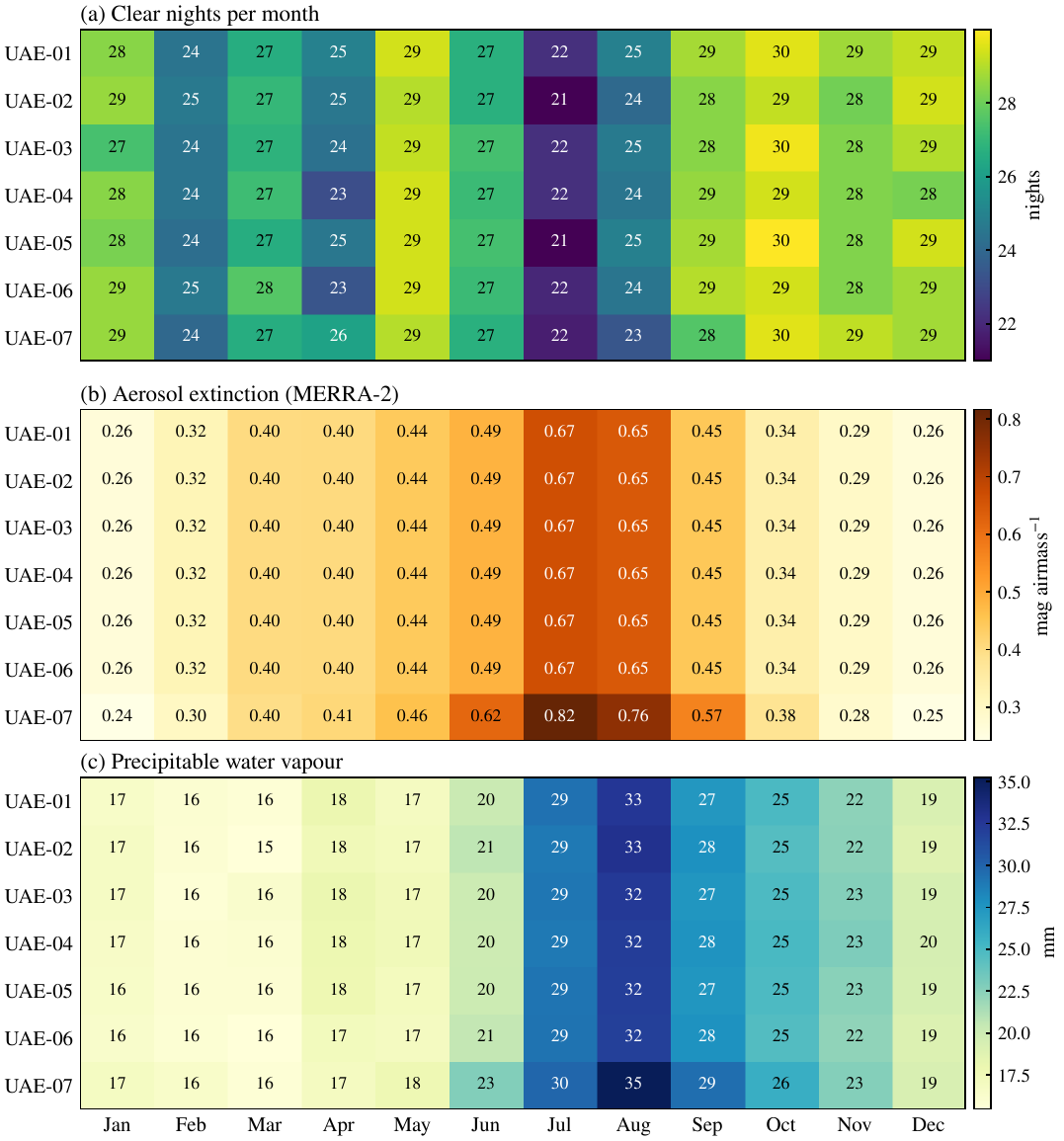}
\caption{Monthly clear nights, aerosol extinction and water vapour at the Emirati candidates.}\label{fig:sea_uae}
\end{figure}
\clearpage

\subsection{Kuwait}\label{app:kuwait}

\begin{figure}[H]\centering
\includegraphics[width=1.0\textwidth]{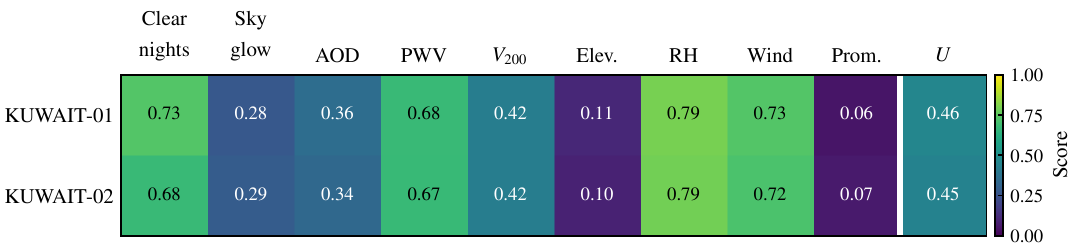}
\caption{Criterion scores of the Kuwaiti candidates.}\label{fig:scores_kuwait}
\end{figure}
\begin{figure}[H]\centering
\includegraphics[width=1.0\textwidth]{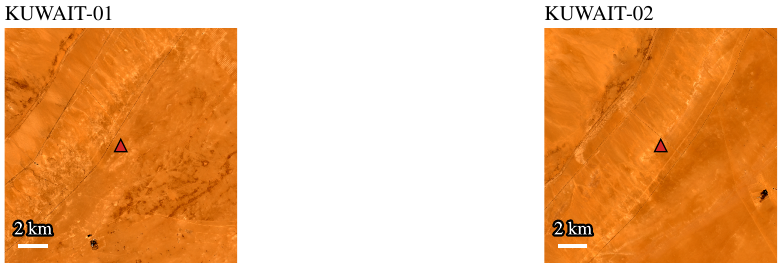}
\caption{Sentinel-2 views around the Kuwaiti candidates.}\label{fig:s2_kuwait}
\end{figure}
\begin{figure}[H]\centering
\includegraphics[width=1.0\textwidth]{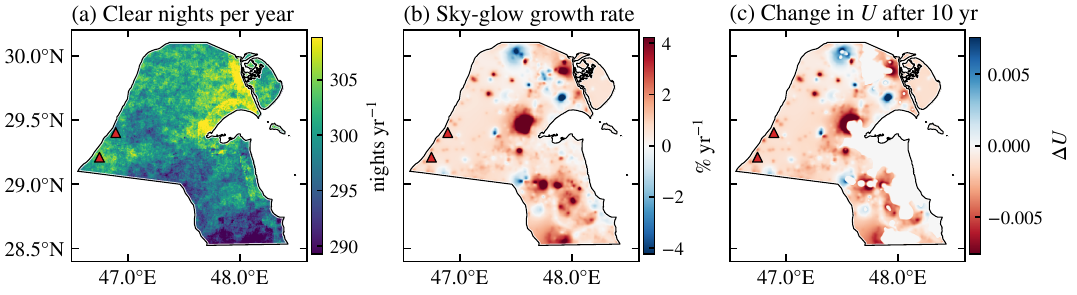}
\caption{Clear nights, sky-glow growth and projected change in suitability for Kuwait.}\label{fig:out_kuwait}
\end{figure}
\begin{figure}[H]\centering
\includegraphics[width=1.0\textwidth]{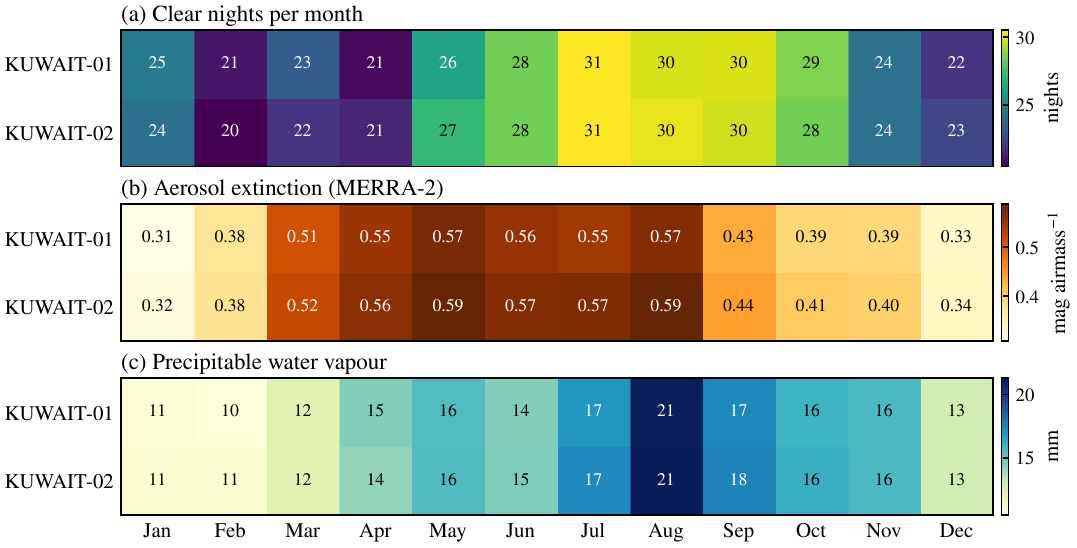}
\caption{Monthly clear nights, aerosol extinction and water vapour at the Kuwaiti candidates.}\label{fig:sea_kuwait}
\end{figure}

\subsection{Qatar}\label{app:qatar}

\begin{figure}[H]\centering
\includegraphics[width=\textwidth]{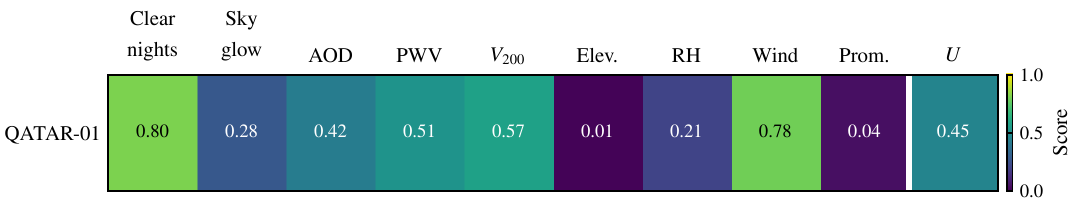}
\caption{Criterion scores of the Qatari candidate.}\label{fig:scores_qatar}
\end{figure}
\begin{figure}[H]\centering
\includegraphics[width=0.8\textwidth]{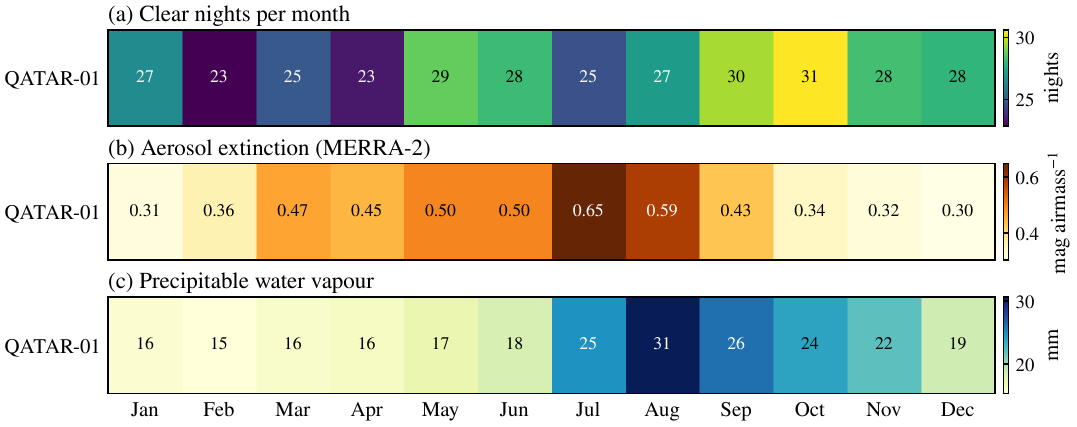}
\caption{Monthly clear nights, aerosol extinction and water vapour at the Qatari candidate.}\label{fig:sea_qatar}
\end{figure}
\begin{figure}[H]\centering
\includegraphics[width=0.6\textwidth]{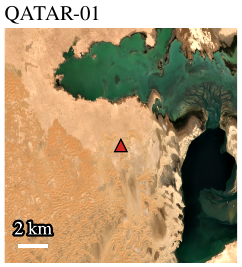}
\caption{Sentinel-2 view around the Qatari candidate.}\label{fig:s2_qatar}
\end{figure}
\begin{figure}[H]\centering
\includegraphics[width=1.0\textwidth]{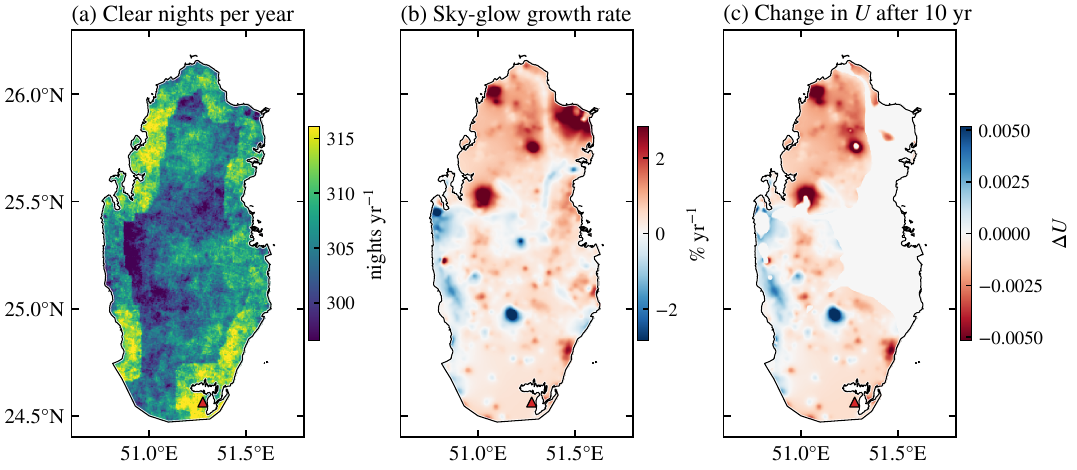}
\caption{Clear nights, sky-glow growth and projected change in suitability for Qatar.}\label{fig:out_qatar}
\end{figure}
\clearpage

\subsection{Bahrain}\label{app:bahrain}

\begin{figure}[H]\centering
\includegraphics[width=1.0\textwidth]{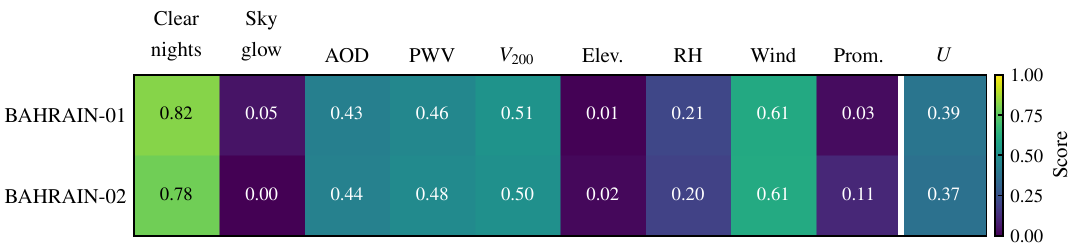}
\caption{Criterion scores of the two Bahraini locations, obtained with the stand-off relaxed.}\label{fig:scores_bahrain}
\end{figure}
\begin{figure}[H]\centering
\includegraphics[width=1.0\textwidth]{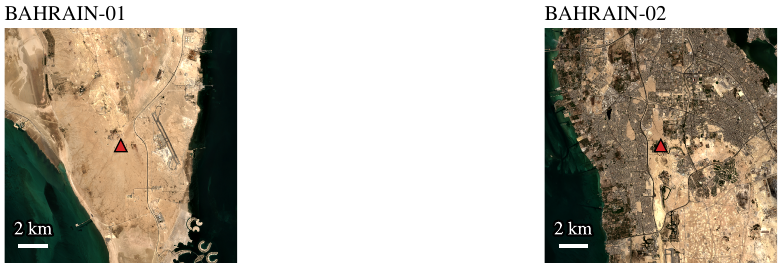}
\caption{Sentinel-2 views around the Bahraini locations.}\label{fig:s2_bahrain}
\end{figure}
\begin{figure}[H]\centering
\includegraphics[width=1.0\textwidth]{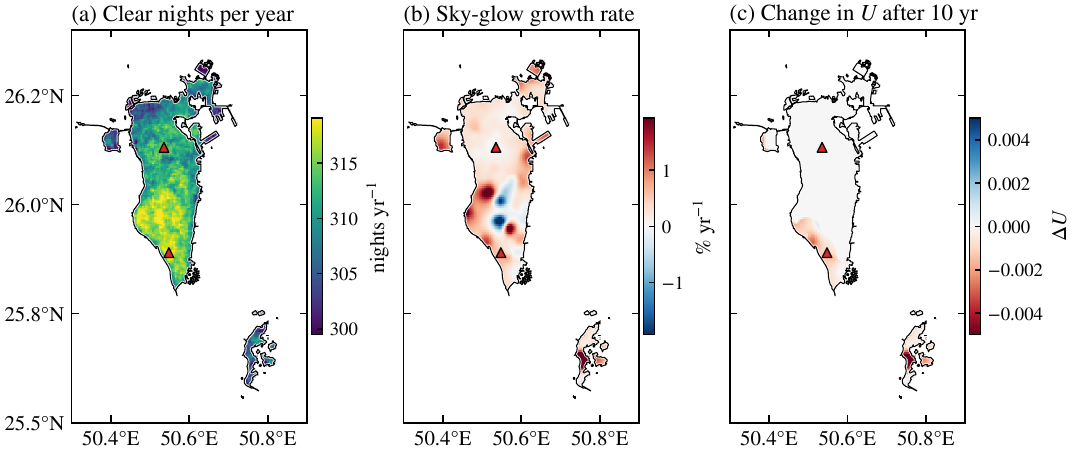}
\caption{Clear nights, sky-glow growth and projected change in suitability for Bahrain.}\label{fig:out_bahrain}
\end{figure}
\begin{figure}[H]\centering
\includegraphics[width=1.0\textwidth]{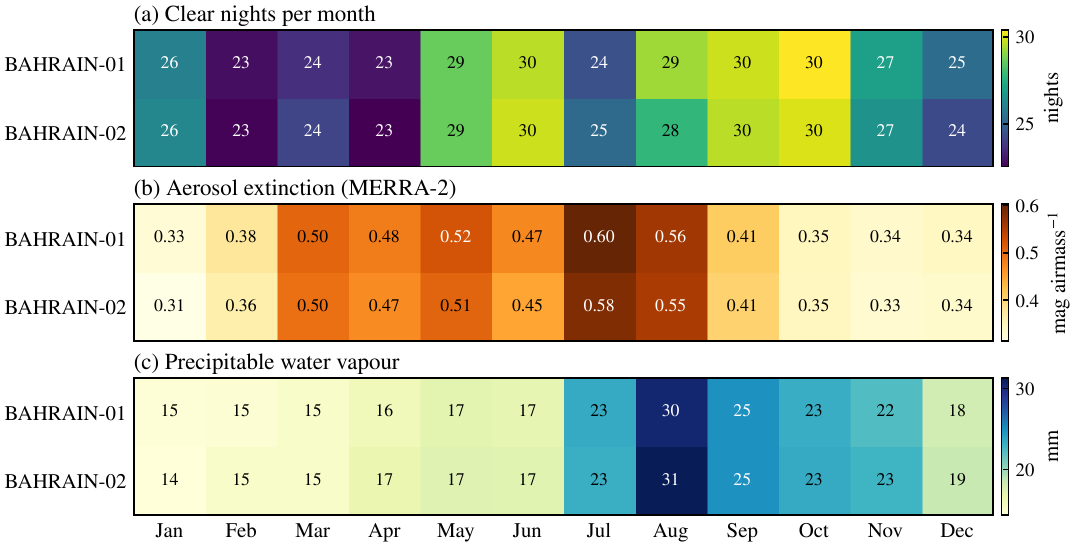}
\caption{Monthly clear nights, aerosol extinction and water vapour at the Bahraini locations.}\label{fig:sea_bahrain}
\end{figure}

\clearpage
\end{appendices}
\bibliography{sn-bibliography}

\end{document}